\documentclass[aps,prd,twocolumn,superscriptaddress,nofootinbib,10pt]{revtex4-2}

\usepackage{amsmath,amssymb,mathrsfs,bm}
\usepackage{graphicx}
\usepackage{xcolor}
\usepackage{booktabs}
\usepackage{amsthm}
\usepackage[colorlinks=true,linkcolor=blue,citecolor=blue,urlcolor=blue]{hyperref}
\usepackage{orcidlink}

\newtheorem{proposition}{Proposition}
\newtheorem{theorem}{Theorem}
\newtheorem{corollary}{Corollary}

\newcommand{\Lie}{\mathcal{L}}
\newcommand{\CparL}{\mathfrak{C}_{\ell}}
\newcommand{\CparN}{\mathfrak{C}_{n}}
\newcommand{\Ccross}{\mathfrak{C}_{\times}}
\newcommand{\SCross}{\mathfrak{S}_{\times}}
\newcommand{\ThetaW}{\Theta^{\rm W}}
\newcommand{\Pmix}{\mathcal{P}_{\ell n}}
\newcommand{\Q}{\mathcal{Q}}

\newcommand{\Y}{\mathcal Y}

\begin{document}

\title{Probing modified gravity through the trapping of light}

\author{Francisco S. N. Lobo}
	\email{fslobo@ciencias.ulisboa.pt}
	\affiliation{Instituto de Astrof\'isica e Ci\^encias do Espa\c{c}o, Faculdade de Ci\^encias da Universidade de Lisboa, Edif\'icio C8, Campo Grande, P-1749-016 Lisbon, Portugal}
	\affiliation{Departamento de F\'isica, Faculdade de Ci\^encias da Universidade de Lisboa, Edif\'icio C8, Campo Grande, P-1749-016 Lisbon, Portugal}

\date{\today}

\begin{abstract}
We develop quantitative criteria for marginal-sphere recovery in spherical modified gravity, continuing the local trapping obstructions of a companion Letter through source-amplitude bounds and exact dynamical applications. Non-affine, boost-covariant transport laws separate longitudinal null focusing from the mixed channel that transports the opposite expansion. Their integrated forms specify the compensation needed to restore marginality, and a recovery-before-focusing obstruction bounds when that compensation can be completed within a regular segment. In metric $f(R)$ gravity with $F=df/dR>0$, the Wald-area variable $Fr^2$ removes scalaron acceleration from longitudinal focusing and all scalaron derivatives from weighted cross-transport. We establish the corresponding budgets and a Jordan-frame focusing bound, with an explicit conformal-normalization check. An established time-dependent vacuum $f(R)\propto R^{3/2}$ background provides an exact application: area and Wald-area expansions recover at different positions on the same ingoing null generator while both longitudinal curvature channels remain positive. Closed recovery integrals locate the two marginal crossings before the central caustic. Reissner--Nordstr\"om, a charged nonconstant-curvature solution, and charged Vaidya provide complementary tests of compensation, off-horizon Wald-area marginality, and marginal-tube motion. The results concern regular null segments and do not imply global escape or Cauchy-horizon stability.
\end{abstract}

\maketitle

\section{Introduction}
\label{sec:introduction}

A future trapped sphere has a simple local characterization: its area decreases along both future-directed radial null directions. Even the null family designated outgoing therefore propagates toward smaller symmetry spheres. The designation ``outgoing'' identifies a continuously chosen null direction; it does not guarantee that the areal radius increases along it. Whether this trapped behavior can cease is an important question in models of regular black holes, inner horizons, wormhole throats, and black-hole-to-white-hole transitions. To answer it, however, one must specify how the geometry is being followed. Transporting the outgoing expansion along an outgoing ray tests longitudinal focusing, whereas transporting the same expansion along an ingoing ray tests cross-focusing. These operations describe different changes and probe different curvature components~\cite{Raychaudhuri1955,Hayward1994,Maciel2024}. A condition that constrains one operation need not constrain the other.

In General Relativity (GR), Einstein's equation relates the matter null energy condition (NEC), $T_{\mu\nu}k^\mu k^\nu\geq0$, to the null convergence condition (NCC), $R_{\mu\nu}k^\mu k^\nu\geq0$. This relation connects the properties of matter to the curvature contribution governing null focusing. In modified gravity, additional gravitational degrees of freedom generally break that identification. Although an effective stress tensor remains an algebraically valid way to write the field equations, its positivity combines physical matter with additional gravitational terms. It therefore does not, by itself, identify which physical sector changes a given expansion~\cite{CapozzielloLoboMimoso2014,CapozzielloLoboMimoso2015,MartinMorunoVisser2017,KontouSanders2020}. Throughout this work, we keep the physical matter tensor separate from those terms, so that the geometric transport laws and their field-equation sources can be examined independently.

Our starting point is the propagation geometry of spherical light fronts. Two longitudinal Ricci projections control the radial expansions along their respective null families. A mixed Einstein projection, together with the intrinsic curvature of the symmetry sphere, controls transport in the opposite null direction. We organize these relations into a \emph{bi-null convergence hierarchy}. Here ``hierarchy'' distinguishes geometric, matter, and theory-specific source levels; it does not imply an ordering among the independent transport channels. Multiplying the propagation equations by appropriate radial weights converts them into exact flux balances. This formulation makes it possible to distinguish an instantaneous source sign from its accumulated effect along a ray. The resulting statements are local or apply to finite regular segments, complementing the global assumptions and conclusions of singularity theorems~\cite{Penrose1965,HawkingPenrose1970,Wald1984}.

The physical motivation is that different compact-object processes require different derivatives. Static longitudinal convergence constrains radial metric monotonicity~\cite{WangBattista2026,MunozPalmaStatic}, whereas the earlier horizon-regular cross-focusing analysis establishes an area-weighted obstruction and an outer--inner balance in spherical $f(R)$ gravity~\cite{MunozPalmaCross}. Kinematical transitions between singular, regular, and bouncing geometries likewise require careful identification of the relevant null defocusing~\cite{BorissovaLiberatiVisser2025,BorissovaLiberatiVisser2026}. For example, a nondegenerate minimum of areal radius along a null ray tests a longitudinal channel~\cite{HochbergVisser1998}. Modified gravity can supply the required geometric defocusing without a negative physical matter projection~\cite{HarkoLoboMakSushkov2013,ShaikhKar2016}. By contrast, the return of an outgoing expansion to zero along an ingoing ray is governed by cross-transport. Neither process can automatically be identified with evolution along a moving marginal boundary, whose tangent generally combines both null directions.

The companion Letter~\cite{LoboPRLCompanion} establishes the central area and Wald-area persistence obstructions: specified sign conditions prevent either radial expansion from recovering along a regular ingoing generator. We retain the identities needed for a self-contained development, but pursue an additional, quantitative question. If a convergence channel changes sign, is its negative contribution large enough to compensate the flux deficit accumulated earlier? A sign reversal alone does not answer this question, because a sufficiently weak or short-lived negative contribution may leave the expansion negative. There is also a competing limitation: longitudinal focusing may end the regular segment before the required compensation can occur. The recovery budgets and the recovery-before-focusing obstruction address these issues under explicit source bounds. Budget magnitudes are evaluated with a specified null normalization, while the balance relations and exclusion statements are formulated covariantly.

The distinction from the Letter thus lies in the quantitative consequences and their applications. The compensation-distance estimate and the combined focusing obstruction begin with strictly negative interior flux data; an initial outer marginal sphere is not required. This allows the analysis to start within an already trapped segment and ask what subsequent evolution would be necessary for recovery. The time-dependent example explicitly locates the two recoveries, classifies their crossings, and evaluates the compensating integrals. Throughout, the underlying geometric transport equations, the longitudinal generalized-expansion equation, and the power-law cosmological background are attributed to their respective sources. Appendix~\ref{app:dynamic-check} provides analytic checks of the complete dynamical benchmark throughout its stated regular domain.

Metric $f(R)$ gravity offers a particularly transparent setting in which to resolve the sources. With $F=df/dR>0$, the variable $Fr^2$ is proportional to stationary Wald entropy~\cite{Wald1993,IyerWald1994} and to the sphere area in the conformally related Einstein frame. Its fractional null derivatives define generalized expansions that need not have the same signs or zeros as the geometric area expansions. Generalized expansions, their longitudinal focusing laws, and entropy-based marginal surfaces are established constructions~\cite{FaraoniNielsen2011,HollandsWaldZhang2024,KongTianZhangZhao2025,FurugoriEtAl2025,JiaQiGao2026,Qi2026}. We use the established longitudinal equation and combine it with the spherical weighted cross equation of the Letter, its algebraic source threshold, finite compensation budgets, and a quantitative focusing bound. Away from stationarity, ``Wald-area'' names the transported variable; it does not identify that variable with every prescription for dynamical black-hole entropy. The distinction between geometric area and gravitationally weighted area remains explicit throughout.

The exact applications illustrate the different questions that these tools answer. The Reissner--Nordstr\"om (RN) solution supplies a closed compensation integral, making the separation between source reversal and marginal recovery explicit. A charged nonconstant-curvature branch distinguishes ordinary area marginality from simultaneous Wald-area marginality away from Killing horizons. Charged Vaidya then shows why the motion of a marginal tube must be distinguished from transport along a null generator. Together, these examples establish the geometric and interpretative checks needed before considering an evolving additional gravitational degree of freedom.

The final benchmark is a time-dependent vacuum power-law solution with nonconstant $F$. It realizes two distinct recovery locations on the same ingoing generator while both longitudinal curvature channels remain strictly positive. This provides an exact setting in which geometric and weighted recovery can be compared while the scalaron evolves. The background belongs to a known class of power-law cosmologies; it is not introduced as a new black-hole metric. Its purpose is to test the transport balances in a fully constrained active-scalaron solution and to show why longitudinal curvature signs alone do not determine cross-direction recovery.

The paper is organized as follows. Section~\ref{sec:geometry} develops the geometric transport laws and compensation estimates. Section~\ref{sec:dictionary} resolves their field-equation sources into physical matter and additional gravitational contributions. Section~\ref{sec:entropy} presents the Wald-area budgets, focusing bounds, combined obstruction, and conformal check. Section~\ref{sec:examples} examines the exact applications, including the dynamical active-scalaron solution. Section~\ref{sec:conclusions} discusses the scope of the results and the investigations they make possible. The appendices provide the coordinate derivations, covariance checks, and analytic verification of the dynamical benchmark.

\section{Spherical bi-null geometry}
\label{sec:geometry}

\subsection{Null normals and expansions}

Consider a four-dimensional spherically symmetric spacetime written invariantly as
\begin{equation}
	g_{\mu\nu}=h_{\mu\nu}+r^2\gamma_{\mu\nu},
	\label{eq:warped-metric}
\end{equation}
where $h_{\mu\nu}$ is the Lorentzian metric on the two-dimensional normal space,
$\gamma_{\mu\nu}$ is the unit two-sphere metric, and $r$ is the areal radius.
We use signature $(-,+,+,+)$ and sphere area $\mathcal A=4\pi r^2$. For a scalar $X$, $k(X)=k^\mu\nabla_\mu X=\Lie_kX$. For any tensor $Y_{\mu\nu}$ and radial vectors $a,b$, write $Y_{ab}=Y_{\mu\nu}a^\mu b^\nu$ and $\nabla_a\nabla_b X=a^\mu b^\nu\nabla_\mu\nabla_\nu X$; the latter is a contracted Hessian, not an iterated directional derivative. The notation $\nabla_a b$ denotes covariant differentiation of a vector. We use $R_{\mu\nu}$, $R=g^{\mu\nu}R_{\mu\nu}$, $G_{\mu\nu}=R_{\mu\nu}-Rg_{\mu\nu}/2$, and $\Box=g^{\mu\nu}\nabla_\mu\nabla_\nu$.
\begin{equation}
Y_{\ell\ell}=Y_{\mu\nu}\ell^\mu\ell^\nu,\quad
Y_{nn}=Y_{\mu\nu}n^\mu n^\nu,\quad
Y_{\ell n}=Y_{\mu\nu}\ell^\mu n^\nu.
\label{eq:null-contraction-notation}
\end{equation}
Let $(\ell^\mu,n^\mu)$ be future-directed radial null vectors normalized by
\begin{equation}
	\ell^2=n^2=0,
	\qquad
	\ell\cdot n=-1.
	\label{eq:null-normalization}
\end{equation}
We assume a $C^2$ metric for the geometric identities. Where the metric $f(R)$ equations are used, the metric and Lagrangian are sufficiently differentiable for $F$ to be $C^2$ and for all displayed field-equation components to exist continuously. The null frame is smooth and future directed. On each compact regular segment, $r>0$, the selected frame is finite and smooth, and the expansions and curvature coefficients in the relevant law are finite and continuous. Wald-area statements additionally require finite $F>0$ and finite first and second derivatives of $F$ in that frame; compactness then bounds $r$ and $F$ away from zero. The null expansions of the symmetry spheres are
\begin{equation}
	\theta_{(\ell)}=\frac{2}{r}\ell(r),
	\qquad
	\theta_{(n)}=\frac{2}{r}n(r).
	\label{eq:null-expansions}
\end{equation}
{The local boost freedom, parametrized by a smooth real function $\alpha$,}
\begin{equation}
\ell^\mu\rightarrow e^{\alpha}\ell^\mu,
\qquad
n^\mu\rightarrow e^{-\alpha}n^\mu
\label{eq:boost}
\end{equation}
preserves Eq.~\eqref{eq:null-normalization}. {The expansions transform as
$\theta_{(\ell)}\rightarrow e^\alpha\theta_{(\ell)}$ and
$\theta_{(n)}\rightarrow e^{-\alpha}\theta_{(n)}$.} Their zeros and the sign of their product are
therefore invariant.

The inaffinities are defined by
\begin{equation}
	\nabla_{\ell}\ell^\mu=\kappa_{\ell}\ell^\mu,
	\qquad
	\nabla_n n^\mu=\kappa_n n^\mu.
	\label{eq:inaffinities}
\end{equation}
Spherical radial congruences are twist free and shear free. Their non-affine
Raychaudhuri equations are
\begin{align}
	\Lie_{\ell}\theta_{(\ell)}
	&=\kappa_{\ell}\theta_{(\ell)}
	-\frac12\theta_{(\ell)}^2-R_{\ell\ell},
	\label{eq:ray-l}\\
	\Lie_n\theta_{(n)}
	&=\kappa_n\theta_{(n)}
	-\frac12\theta_{(n)}^2-R_{nn},
	\label{eq:ray-n}
\end{align}

For cross-transport along an ingoing generator, we choose $n^\mu$ affine and
parallel transport $\ell^\mu$ along it,
\begin{equation}
	\kappa_n=0,
	\qquad
	\nabla_n\ell^\mu=0.
	\label{eq:cross-gauge}
\end{equation}
This gauge is preserved by residual boosts that are constant along the
generator. The spherical cross-focusing equation is then
\begin{equation}
	\Lie_n\theta_{(\ell)}
	=-\theta_{(\ell)}\theta_{(n)}
	-\frac{1}{r^2}+G_{\ell n},
	\label{eq:cross-focusing}
\end{equation}
{where $G_{\ell n}$ is the mixed Einstein-tensor contraction defined above.} The analogous equation with
$\ell$ and $n$ exchanged holds in the corresponding outgoing affine gauge.

\subsection{The independent convergence triplet}

We define the oriented bi-null convergence triplet
\begin{equation}
	\mathord{
		\CparL\equiv R_{\ell\ell},
		\qquad
		\Ccross\equiv\frac{1}{r^2}-G_{\ell n},
		\qquad
		\CparN\equiv R_{nn}.}
	\label{eq:convergence-triplet}
\end{equation}
Positive longitudinal components produce same-direction focusing. {We use ``cross/transverse'' for $\Ccross$ to emphasize that it governs transport along the opposite null direction; it is not a component tangent to the symmetry sphere, but the specific combination of the mixed normal-space Einstein projection and the sphere-curvature term that appears in spherical cross-focusing.} The chosen
sign of $\Ccross$ is such that $\Ccross>0$ decreases the area-weighted
opposite expansion and gives the future-outer sign at a marginal sphere.

Under a boost, the longitudinal channels transform as $\CparL\mapsto e^{2\alpha}\CparL$ and $\CparN\mapsto e^{-2\alpha}\CparN$, while $\Ccross$ is invariant. Their signs do not depend on the positive normalization of the frame. No matrix-positivity condition is assumed: the channels are tested separately according to the expansion they transport.

\subsection{Exact transport identities}

The radial weights appearing below are fixed by the spherical geometry,
rather than chosen ad hoc.  In the longitudinal Raychaudhuri equations,
$r$ is the integrating factor that cancels the quadratic
self-focusing term, since $r\theta_{(k)}=2k(r)$.  In the cross-focusing
equation, the natural integrating factor is instead $r^2$, because
$\Lie_n(r^2)=r^2\theta_{(n)}$ exactly cancels the mixed product
$\theta_{(\ell)}\theta_{(n)}$.  Geometrically, $r\theta_{(k)}$ measures
the radial velocity, whereas $r^2\theta_{(\ell)}$ is proportional to the
outgoing area flux of the symmetry spheres.

\begin{proposition}[Bi-null area transport]
	\label{prop:transport}
	In an affine gauge for the relevant transport direction (chosen separately for each longitudinal identity),
	\begin{align}
		\Lie_{\ell}\!\left(r\theta_{(\ell)}\right)
		&=-r\CparL,
		\label{eq:long-transport-l}\\
		\Lie_n\!\left(r\theta_{(n)}\right)
		&=-r\CparN.
		\label{eq:long-transport-n}
	\end{align}
	In the ingoing cross gauge~\eqref{eq:cross-gauge},
	\begin{equation}
		\Lie_n\!\left(r^2\theta_{(\ell)}\right)
		=-r^2\Ccross.
		\label{eq:cross-transport}
	\end{equation}
	The outgoing cross identity follows by exchanging $\ell$ and $n$ and
	choosing the corresponding affine gauge.
\end{proposition}

\begin{proof}
For an affine radial tangent, $r\theta_{(k)}=2k(r)$ converts Raychaudhuri into $2k[k(r)]=-rR_{kk}$. For cross-transport, multiplication of Eq.~\eqref{eq:cross-focusing} by $r^2$ and use of $n(r^2)=r^2\theta_{(n)}$ cancel the product of expansions. These give the three stated identities.
\end{proof}

Equations~\eqref{eq:long-transport-l}--\eqref{eq:cross-transport} are purely
geometric. No gravitational field equation or matter model has been used.

\subsection{Non-affine covariance and integrating factors}
\label{sec:nonaffine}

For a normalized spherical radial pair, differentiating $\ell\cdot n=-1$ gives $\nabla_n\ell=-\kappa_n\ell$. There is no angular component by symmetry. Consequently the arbitrary-frame laws are
\begin{align}
(\Lie_k-\kappa_k)(r\theta_{(k)})&=-rR_{kk},
\label{eq:nonaffine-long}\\
(\Lie_n+\kappa_n)(r^2\theta_{(\ell)})&=-r^2\Ccross.
\label{eq:nonaffine-cross}
\end{align}
The opposite signs of the connection terms reflect the opposite boost weights of the two transported quantities. In particular, the ingoing affine gauge also parallel transports $\ell$ along $n$, but does not generally make $\ell$ affine along itself.

Under a local boost~\eqref{eq:boost},
\begin{align}
\kappa_\ell'&=e^\alpha[\kappa_\ell+\ell(\alpha)],\\
\kappa_n'&=e^{-\alpha}[\kappa_n-n(\alpha)].
\label{eq:kappa-boost}
\end{align}
The longitudinal equations have weights $e^{2\alpha}$ and $e^{-2\alpha}$, respectively; the cross equation is invariant. The signs of the three curvature channels are therefore frame independent under positive boosts, although a plain derivative of a nonmarginal expansion is not.

Let $n=d/ds$ and define the positive integrating factor
\begin{equation}
\mu(s)=\exp\!\left(\int_{s_a}^{s}\kappa_n(s')\,ds'\right).
\label{eq:mu}
\end{equation}
Then the longitudinal and cross equations become
\begin{align}
\frac{d}{ds}[\mu^{-1}r\theta_{(n)}]&=-\mu^{-1}r\CparN,\\
\frac{d}{ds}[\mu r^2\theta_{(\ell)}]&=-\mu r^2\Ccross.
\label{eq:mu-transport}
\end{align}
Thus every affine endpoint law below has a non-affine version with a positive weight. At a marginal sphere the connection term vanishes, so the outer/inner cross sign is also independent of the boost choice.

\subsection{Finite-segment balances}
\label{sec:theorems}

\subsubsection{Weighted endpoint identities}

Let $\gamma$ be an affinely parametrized future-directed ingoing radial null geodesic with tangent $n^\mu=d/d\lambda$. For a finite segment $[\lambda_a,\lambda_b]$, define
\begin{align}
	\mathcal I_n[\gamma]
	&\equiv\int_{\lambda_a}^{\lambda_b}r\CparN\,d\lambda,
	\label{eq:weighted-long-int}\\
	\mathcal I_{\times}[\gamma]
	&\equiv\int_{\lambda_a}^{\lambda_b}r^2\Ccross\,d\lambda.
	\label{eq:weighted-cross-int}
\end{align}
Their signs and vanishing are invariant under positive affine rescalings. These quantities are finite-segment, areal-weighted counterparts of averaged null convergence. {We use the endpoint notation $[X]_a^b\equiv X(\lambda_b)-X(\lambda_a)$. A regular null segment means that $r>0$ and that the metric, chosen null frame, expansions, and curvature quantities entering the relevant transport law remain finite and continuous throughout the segment; in the entropy sector we additionally require $F$ to remain finite and strictly positive.} They have exact boundary meanings,
	\begin{align}
		\left[r\theta_{(n)}\right]_{a}^{b}
		&=-\mathcal I_n[\gamma],
		\label{eq:boundary-long}\\
		\left[r^2\theta_{(\ell)}\right]_{a}^{b}
		&=-\mathcal I_{\times}[\gamma].
		\label{eq:boundary-cross}
	\end{align}

	\begin{proposition}[Marginal-pair balance]
		\label{prop:marginal-balance}
		Along a regular ingoing affine segment:
		\begin{enumerate}
			\item If $\theta_{(n)}=0$ at both endpoints, then
			\begin{equation}
				\int_{\lambda_a}^{\lambda_b}r\CparN\,d\lambda=0.
				\label{eq:n-pair-balance}
			\end{equation}
			\item If $\theta_{(\ell)}=0$ at both endpoints, then
			\begin{equation}
				\int_{\lambda_a}^{\lambda_b}r^2\Ccross\,d\lambda=0.
				\label{eq:l-pair-balance}
			\end{equation}
		\end{enumerate}
		Consequently, a continuous channel that is sign definite and not identically zero cannot connect the corresponding pair of marginal spheres.
	\end{proposition}

	\begin{proof}
		The two identities follow directly from Eqs.~\eqref{eq:boundary-long} and~\eqref{eq:boundary-cross}. If the integrand is continuous, sign definite, and nontrivial, the weighted integral has a strict sign and cannot vanish.
	\end{proof}

The two parts of Proposition~\ref{prop:marginal-balance} describe different mechanisms. For a nontrivial continuous channel, a pair of $n$-marginal spheres requires both signs of same-direction convergence; a pair of $\ell$-marginal spheres transported along $n$ requires both signs in the transverse balance. An identically zero channel instead gives a constant weighted expansion and must be treated separately. They should not be conflated under a single effective NEC.

\subsubsection{Persistence along an ingoing generator}

A marginal sphere is called nondegenerate, in the transport direction under consideration, when the derivative of its vanishing expansion in that direction is nonzero. For the outgoing family transported along $n^\mu$, this means $\Lie_n\theta_{(\ell)}\neq0$; negative and positive signs correspond to the outer and inner orientations, respectively.

A future outer marginal sphere of the outgoing family satisfies
\begin{equation}
	\theta_{(\ell)}=0,
	\qquad
	\theta_{(n)}<0,
	\qquad
	\Lie_n\theta_{(\ell)}<0.
	\label{eq:future-outer-data}
\end{equation}
At such a sphere, Eq.~\eqref{eq:cross-focusing} gives
	\begin{equation}
		\Ccross>0.
		\label{eq:outer-Cx}
	\end{equation}
A future inner marginal sphere has the opposite transverse sign.

\begin{theorem}[Bi-null trapping-persistence theorem]
\label{thm:persistence}
Let $\gamma$ issue from a regular nondegenerate future outer marginal sphere at $\lambda_o$. Suppose that on a subsequent regular segment with $r>0$,
\begin{equation}
	\CparN\geq0,
	\qquad
	\Ccross\geq0.
	\label{eq:bi-null-condition}
\end{equation}
Then, for every $\lambda>\lambda_o$ on that segment,
	\begin{equation}
		\theta_{(n)}<0,
		\qquad
		\theta_{(\ell)}<0.
		\label{eq:persistent-trapped}
\end{equation}
Neither expansion can return to zero. Thus no later regular marginal sphere of either radial family occurs before the generator terminates. If $\CparN\geq0$ continues to hold, the standard focusing bound implies that $\theta_{(n)}$ diverges to $-\infty$ within affine length at most $2/|\theta_{(n)}(\lambda_o)|$, unless the segment leaves the stated regular domain earlier. This is a caustic/expansion bound, not a proof of curvature singularity or geodesic incompleteness.
\end{theorem}

	\begin{proof}
The outer condition makes $r^2\theta_{(\ell)}$ strictly negative immediately beyond $\lambda_o$. Its cross-transport derivative is subsequently nonpositive. Likewise, the initially negative $r\theta_{(n)}$ is nonincreasing under $\CparN\geq0$. Both signs therefore persist. Finally, affine Raychaudhuri gives $d\theta_{(n)}/d\lambda\leq-\theta_{(n)}^2/2$, whose integration gives the stated bound for as long as the regular continuation exists.
\end{proof}

	\begin{corollary}[{Channel reversal for a regular trapped-region exit}]
		\label{cor:exit}
		A generator entering a regular future trapped region cannot leave it along $\gamma$ while both inequalities in Eq.~\eqref{eq:bi-null-condition} hold. More precisely:
		\begin{enumerate}
			\item recovery of $\theta_{(\ell)}$ to zero requires $\Ccross<0$ somewhere, and a nondegenerate future inner marginal sphere satisfies $\Ccross<0$ at the sphere;
			\item recovery of $\theta_{(n)}$ to zero requires $\CparN<0$ somewhere, and a nondegenerate change from $\theta_{(n)}<0$ to $\theta_{(n)}>0$ satisfies $\CparN<0$ at the turning sphere.
		\end{enumerate}
	\end{corollary}

\subsection{Quantitative recovery budgets}
\label{sec:budgets}

The persistence theorem detects a necessary sign reversal. The endpoint laws additionally determine how much compensation is required. On an ingoing affine segment write
\begin{equation}
\Y_n=r\theta_{(n)},\qquad \Y_\times=r^2\theta_{(\ell)},
\end{equation}
with positive weights $w_n=r$ and $w_\times=r^2$. For $i=n,\times$, set
\begin{align}
B_i^+&=\int_a^b w_i\max(\mathfrak C_i,0)\,d\lambda,\\
B_i^-&=\int_a^b w_i\max(-\mathfrak C_i,0)\,d\lambda.
\label{eq:budgets}
\end{align}
Here $\mathfrak C_n=\CparN$ and $\mathfrak C_\times=\Ccross$. The exact relation is
\begin{equation}
\Y_i(b)=\Y_i(a)-B_i^++B_i^-.
\label{eq:budget-identity}
\end{equation}
For interior data $\Y_i(a)<0$, recovery to zero at $b$ requires
\begin{equation}
B_i^-=B_i^++|\Y_i(a)|.
\label{eq:recovery-budget}
\end{equation}
Strict excess makes the endpoint expansion positive; continuity then guarantees an intervening zero, but not its nondegeneracy. A negative source on a short interval may be insufficient to recover the expansion. Conversely, positive integrated convergence can preserve a negative endpoint even when the pointwise persistence hypotheses fail. Persistence on an entire interval is characterized exactly by
\begin{equation}
\int_a^\lambda w_i\mathfrak C_i\,d\lambda'>\Y_i(a)
\quad\hbox{for every interior }\lambda.
\label{eq:cumulative-persistence}
\end{equation}
Equality marks marginal recovery. For initial outer marginal data $\Y_\times(a)=0$, the cumulative cross integral must remain strictly positive before the first return. Non-affine budgets follow from Eq.~\eqref{eq:mu-transport}, replacing the respective variables and weights by their $\mu$-weighted versions.

The numerical budget is not an invariant energy or an ANEC integral. Under $n\mapsto c n$, $\ell\mapsto c^{-1}\ell$, and $d\lambda\mapsto d\lambda/c$ with constant $c>0$, $(\Y_n,B_n^\pm)$ scale by $c$, whereas $(\Y_\times,B_\times^\pm)$ scale by $c^{-1}$. The endpoint equations, the signs, and ratios to a nonzero corresponding initial deficit are invariant. A comparison of magnitudes must therefore retain the same normalization.

For specified interior data, the budgets also bound recovery distance. If $w_i\max(-\mathfrak C_i,0)\leq K_i$ throughout a prospective regular recovery segment, with $K_i>0$, then
\begin{equation}
\lambda_b-\lambda_a\geq
\frac{|\Y_i(a)|+B_i^+}{K_i}
\geq\frac{|\Y_i(a)|}{K_i}.
\label{eq:recovery-distance-bound}
\end{equation}
This follows from $B_i^-\leq K_i(\lambda_b-\lambda_a)$. Thus an amplitude bound on the negative weighted source supplies a necessary affine distance, rather than merely a necessary sign. It does not prescribe a freely selectable source: $K_i$ must be established from a solution, consistent initial data, or an independently justified estimate.

\subsection{Directional and global scope}
\label{sec:directional}

These are obstructions along a specified null generator. For a general normal-space path $X=a\ell+bn$,
\begin{equation}
X(\theta_{(n)})=a\Lie_\ell\theta_{(n)}
+b\Lie_n\theta_{(n)}.
\label{eq:general-path}
\end{equation}
A crossing along $X$ does not by itself determine $R_{nn}$. Likewise, a moving marginal tube need not be a null generator. The hierarchy therefore does not infer global escape to infinity, the end of a complete trapped region, or a black-hole-to-white-hole transition solely from one channel reversal. Section~\ref{sec:vaidya} gives an explicit dynamical illustration of this distinction.

\section{Matter, geometry, and modified-gravity sources}
	\label{sec:dictionary}

\subsection{Three distinct levels of conditions}

Throughout this section, $T_{\mu\nu}$ denotes the stress-energy tensor of physical matter; no modified-gravity contribution is absorbed into it. The abbreviations $T_{\ell\ell}$, $T_{nn}$, and $T_{\ell n}$ use the contraction convention of Eq.~\eqref{eq:null-contraction-notation}.

The hierarchy separates three logically distinct statements. The radial matter null-energy conditions are
	\begin{equation}
		T_{\ell\ell}\geq0,
		\qquad T_{nn}\geq0.
		\label{eq:matter-level}
	\end{equation}
The corresponding geometric convergence conditions are
	\begin{equation}
		\CparL\geq0,
		\qquad \CparN\geq0,
		\qquad \Ccross\geq0.
		\label{eq:geometry-level}
	\end{equation}
Theory-specific source conditions are the field-equation inequalities that imply Eq.~\eqref{eq:geometry-level}.
The two matter inequalities are the radial matter NEC; they do not assert the NEC in every nonradial null direction. The mixed projection $T_{\ell n}$ is not fixed by the NEC and enters the transverse channel independently. In GR, the longitudinal matter and geometric conditions coincide, but the transverse inequality also contains the intrinsic curvature $1/r^2$ of the symmetry spheres.

For a static anisotropic source with orthonormal timelike and radial vectors $(u^\mu,s^\mu)$, {where $u^\mu u_\mu=-1$, $s^\mu s_\mu=1$, and $u^\mu s_\mu=0$,}
\begin{equation}
	\ell^\mu=\frac{u^\mu+s^\mu}{\sqrt2},
	\qquad
	n^\mu=\frac{u^\mu-s^\mu}{\sqrt2},
\end{equation}
one has, in the absence of radial energy flux, with $\rho$ the energy density and $p_r$ the radial pressure measured in this orthonormal frame,
	\begin{equation}
		T_{\ell\ell}=T_{nn}=\frac12(\rho+p_r),
		\qquad
		T_{\ell n}=\frac12(\rho-p_r).
		\label{eq:anisotropic-projections}
	\end{equation}
A radial Maxwell field satisfies $p_r=-\rho$ and therefore saturates the two longitudinal matter projections while giving $T_{\ell n}=\rho>0$. This elementary example already shows why a single NEC cannot encode the full bi-null transport problem.

\subsection{A general extended-gravity dictionary}

Consider the broad Einstein-like representation
\begin{equation}
	g_1(\Psi)\left(G_{\mu\nu}+H_{\mu\nu}\right)
	=8\pi G_{\rm N}\,g_2(\Psi)T_{\mu\nu},
	\label{eq:general-ETG}
\end{equation}
where $G_{\rm N}$ is Newton's constant, $\Psi$ collectively denotes the additional fields or curvature variables, $g_1$ and $g_2$ are scalar coupling functions, and $H_{\mu\nu}$ contains the additional gravitational terms. The notation $G_{\rm N}$ is used here to avoid confusion with the
Einstein tensor $G_{\mu\nu}$. Let
	\begin{equation}
		\bar g\equiv\frac{g_1}{g_2}>0.
		\label{eq:positive-coupling-general}
	\end{equation}
	Then the convergence triplet is
	\begin{align}
		\CparL
		&=\frac{8\pi G_{\rm N}}{\bar g}T_{\ell\ell}-H_{\ell\ell},
		\label{eq:general-C-l}\\
		\CparN
		&=\frac{8\pi G_{\rm N}}{\bar g}T_{nn}-H_{nn},
		\label{eq:general-C-n}\\
		\Ccross
		&=\frac1{r^2}-\frac{8\pi G_{\rm N}}{\bar g}T_{\ell n}+H_{\ell n}.
		\label{eq:general-C-x}
	\end{align}

These equations resolve the curvature channels that an effective-fluid formulation combines. They leave the physical matter projections explicit and identify exactly which geometric terms change each transport channel.

If matter is nonminimally coupled, $\nabla_\mu T^{\mu\nu}$ need not vanish. This affects the dynamical evolution of the matter projections but does not alter the purely geometric transport laws in Proposition~\ref{prop:transport}. The source inequalities must then be checked together with the modified conservation equations rather than interpreted as autonomous fluid conditions.

\subsection{Metric \texorpdfstring{$f(R)$}{f(R)} gravity}

We now specialize to metric $f(R)$ gravity, setting $G_{\rm N}=c=\hbar=1$,
	\begin{equation}
		S=\frac{1}{16\pi}\int d^4x\sqrt{-g}\,f(R)+S_m,
		\label{eq:fR-action}
	\end{equation}
where $S_m$ is the physical matter action and $T_{\mu\nu}\equiv-2(-g)^{-1/2}\delta S_m/\delta g^{\mu\nu}$. With field equations
	\begin{equation}
		F G_{\mu\nu}
		=8\pi T_{\mu\nu}
		+\nabla_\mu\nabla_\nu F
		-g_{\mu\nu}\Box F
		+\frac12(f-FR)g_{\mu\nu},
		\label{eq:fR-Einstein}
	\end{equation}
where $F\equiv f_R\equiv df/dR$; we refer to this extra scalar degree of freedom, or equivalently to its nontrivial radial/null profile, as the scalaron sector. We assume
	\begin{equation}
		F>0
		\label{eq:F-positive}
	\end{equation}
on the region considered. This is required for a positive effective coupling and for the entropy interpretation developed below, although it is not the complete set of viability conditions~\cite{SotiriouFaraoni2010,DeFeliceTsujikawa2010}.

Transport is distinct from perturbative stability. The trace equation is
\begin{equation}
3\Box F+FR-2f=8\pi T,\quad T=g^{\mu\nu}T_{\mu\nu}.
\label{eq:fR-trace}
\end{equation}
Where $f_{RR}\neq0$ permits local inversion, the Legendre potential obeys
\begin{equation}
\mathcal U(F)=FR-f,\quad \mathcal U_{,F}=R,\quad
\mathcal U_{,FF}=1/f_{RR}.
\label{eq:scalaron-Legendre}
\end{equation}
The standard scalaron mass on a constant-curvature background is
\begin{equation}
m_{\rm sc}^2=\frac{F_0-R_0f_{RR,0}}{3f_{RR,0}}.
\label{eq:scalaron-mass}
\end{equation}
The Dolgov--Kawasaki high-curvature sign criterion $f_{RR}>0$~\cite{DolgovKawasaki2003,SotiriouFaraoni2010,DeFeliceTsujikawa2010} and $F>0$ are complementary restrictions, not a full stability test. Neither fixes the signs of the transport channels. On a nonconstant-curvature background, coupled metric, scalar, and matter perturbations require a separate analysis.

The longitudinal channels are
	\begin{align}
		F\CparL
		&=8\pi T_{\ell\ell}
		+\nabla_\ell\nabla_\ell F,
		\label{eq:fR-C-l}\\
		F\CparN
		&=8\pi T_{nn}
		+\nabla_n\nabla_n F.
		\label{eq:fR-C-n}
	\end{align}
	The mixed field equation is
	\begin{equation}
		F G_{\ell n}=\Pmix,
		\label{eq:Pmix-eq}
	\end{equation}
	where
	\begin{equation}
		\Pmix\equiv
		8\pi T_{\ell n}
		+\nabla_\ell\nabla_nF
		+\Box F
		+\frac12(FR-f).
		\label{eq:Pmix-def}
	\end{equation}
	Hence
	\begin{equation}
		\mathord{
			F\Ccross
			=\frac{F}{r^2}-\Pmix.}
		\label{eq:fR-C-x}
	\end{equation}
The matter NEC therefore fixes neither longitudinal convergence nor cross-convergence by itself. Scalaron Hessians may reinforce or oppose the matter projections, while the transverse channel also contains the algebraic potential and the intrinsic curvature threshold.

For the area recoveries of Corollary~\ref{cor:exit}, the necessary source reversals are, respectively,
\begin{align}
8\pi T_{nn}+\nabla_n\nabla_n F&<0,\\
\Pmix&>F/r^2.
\label{eq:source-reversals}
\end{align}
If $T_{nn}\geq0$, recovery of the ingoing expansion along $n$ requires a negative scalaron Hessian strong enough to dominate that matter projection. The mixed reversal tests a different combination and is not an NEC violation.

\section{Entropy-resolved convergence in $f(R)$ gravity}
\label{sec:entropy}

\subsection{Wald-density expansion}

For a stationary horizon in metric $f(R)$ gravity, the Noether-charge entropy is
\begin{equation}
	{S_{\rm W}=\frac{F\mathcal A}{4}=\pi F r^2.}
	\label{eq:Wald-entropy}
\end{equation}
{Away from stationarity, we use $Fr^2$ as a local Wald-area (equivalently, sphere-integrated Wald-density) variable. It is not, in general, the complete dynamical black-hole entropy of Hollands, Wald, and Zhang, which contains nonstationary corrections in its perturbative domain of validity~\cite{HollandsWaldZhang2024}. Its role here is exact and quasi-local within metric $f(R)$ gravity: it is the conformally natural area variable and is closely related to generalized or entropy-marginal apparent-horizon constructions~\cite{FaraoniNielsen2011,KongTianZhangZhao2025,FurugoriEtAl2025,JiaQiGao2026}.}

For any radial null vector $k^\mu$, define the entropy expansion
\begin{equation}
	\ThetaW_{(k)}
	\equiv\frac{1}{Fr^2}\Lie_k(Fr^2)
	=\theta_{(k)}+k(\ln F).
	\label{eq:entropy-expansion}
\end{equation}
Zeros of $\ThetaW_{(k)}$ are entropy-marginal rather than area-marginal spheres. Throughout this paper, ``entropy-marginal'' refers specifically to marginality of the local $Fr^2$ Wald-area variable defined above; away from stationarity, it is not asserted to coincide with marginality of the most general dynamical gravitational-entropy functional.

Under the conformal transformation to the Einstein frame,
\begin{equation}
	\widetilde g_{\mu\nu}=F g_{\mu\nu},
	\qquad
	\widetilde r=\sqrt{F}\,r,
	\label{eq:Einstein-frame}
\end{equation}
an affinely parametrized Jordan-frame null vector $k^\mu$ is mapped to the affine Einstein-frame vector $\widetilde k^\mu=F^{-1}k^\mu$. Its area expansion is
\begin{equation}
	\widetilde\theta_{(\widetilde k)}
	=\frac{1}{F}\ThetaW_{(k)}.
	\label{eq:entropy-conformal}
\end{equation}
Thus signs and zeros are preserved for the corresponding null direction when $F>0$. This statement concerns each affine direction separately. It does not assert that both individually affine transformed normals retain unit mutual normalization.

\subsection{Longitudinal entropy focusing}

The following established generalized-expansion identity is included to fix conventions and to connect the cross budgets to longitudinal focusing. It is the four-dimensional shear-free specialization of the scalar--tensor result of Faraoni and Nielsen~\cite{FaraoniNielsen2011} and the nonlinear $f(R)$ equation of Qi~\cite{Qi2026}.
\begin{proposition}[Longitudinal Wald-area focusing]
\label{thm:entropy-focusing}
For an affine radial null tangent $k=d/d\lambda$ in a regular region with $F>0$,
\begin{equation}
\frac{d\ThetaW_{(k)}}{d\lambda}
=-\frac12\theta_{(k)}^2-[k(\ln F)]^2-\frac{8\pi}{F}T_{kk}.
\label{eq:entropy-Raychaudhuri}
\end{equation}
Hence $T_{kk}\geq0$ makes $\ThetaW_{(k)}$ nonincreasing, with equality in its derivative only where $\theta_{(k)}=k(F)=T_{kk}=0$.
\end{proposition}
\begin{proof}
The affine null field equation gives $R_{kk}=(8\pi T_{kk}+d^2F/d\lambda^2)/F$. Substitution into Raychaudhuri and differentiation of $\ThetaW_{(k)}=\theta_{(k)}+k(\ln F)$ cancel the two terms containing $d^2F/d\lambda^2$. The remaining terms are Eq.~\eqref{eq:entropy-Raychaudhuri}.
\end{proof}
The identity is entirely in the Jordan frame and retains the physical matter projection. It can enforce Wald-area focusing even where the scalaron Hessian permits area defocusing. Our additional use of this equation is the quantitative comparison with the independent cross-recovery budget below.

\begin{corollary}[No entropy bounce under the matter NEC]
	\label{cor:no-entropy-bounce}
	If $F>0$ and $T_{kk}\geq0$, $Fr^2$ cannot have a nondegenerate local minimum along a future affine radial null geodesic. More generally, $\ThetaW_{(k)}$ cannot cross from negative to positive. A regular entropy bounce requires violation of the physical matter NEC.
\end{corollary}

Area and entropy bounces are therefore distinct. Modified gravity may support a minimum of $r$ with ordinary matter satisfying the NEC, provided the scalaron Hessian makes $R_{kk}<0$. The corresponding Wald-density functional need not have a minimum.

\subsection{Entropy-weighted cross-focusing}

The mixed entropy transport law is even more restrictive. In the ingoing affine and parallel-transport gauge~\eqref{eq:cross-gauge}, define
\begin{equation}
	\mathcal J_{\ell|n}
	\equiv Fr^2\ThetaW_{(\ell)}
	=\Lie_{\ell}(Fr^2).
	\label{eq:entropy-flux}
\end{equation}
{The flux is built along $\ell$ and transported along $n$.}

\begin{theorem}[Entropy-weighted cross-focusing]
	\label{thm:entropy-cross}
	In spherical metric $f(R)$ gravity,
	\begin{equation}
		\mathord{
			\Lie_n\mathcal J_{\ell|n}
			=-F+r^2\left[8\pi T_{\ell n}
			+\frac12(FR-f)\right].}
		\label{eq:entropy-cross}
	\end{equation}
	All scalaron derivative terms cancel. Equivalently, defining
	\begin{equation}
		\SCross
		\equiv\frac{F}{r^2}
		-8\pi T_{\ell n}
		-\frac12(FR-f),
		\label{eq:entropy-cross-convergence}
	\end{equation}
	one has
	\begin{equation}
		\Lie_n\mathcal J_{\ell|n}=-r^2\SCross.
		\label{eq:entropy-cross-compact}
	\end{equation}
\end{theorem}

\begin{proof}
	Starting from Eq.~\eqref{eq:entropy-flux}, use $\nabla_n\ell^\mu=0$ to obtain
	\begin{align}
		\Lie_n\mathcal J_{\ell|n}
		={}&-F+r^2FG_{\ell n}
		+r^2\nabla_\ell\nabla_nF
		\notag\\
		&+r^2\theta_{(\ell)}n(F)
		+r^2\theta_{(n)}\ell(F).
		\label{eq:entropy-cross-intermediate}
	\end{align}
	For a spherically symmetric scalar,
	\begin{equation}
		\Box F
		=-2\nabla_\ell\nabla_nF
		-\theta_{(\ell)}n(F)
		-\theta_{(n)}\ell(F).
		\label{eq:box-null-decomp}
	\end{equation}
	Substitution of Eqs.~\eqref{eq:Pmix-eq}--\eqref{eq:Pmix-def} into Eq.~\eqref{eq:entropy-cross-intermediate} then cancels every derivative of $F$ and gives Eq.~\eqref{eq:entropy-cross}.
\end{proof}

At an entropy-marginal sphere, $\ThetaW_{(\ell)}=0$ and therefore $\mathcal J_{\ell|n}=0$. Since $F$ and $r$ are positive, the sign of $\Lie_n\ThetaW_{(\ell)}$ is the sign of $-\SCross$. Thus a future-outer entropy-marginal sphere has $\SCross>0$, whereas a future-inner entropy-marginal sphere has $\SCross<0$.

\begin{proposition}[Entropy-marginal balance and obstruction]
	\label{prop:entropy-balance}
	If two entropy-marginal spheres of the outgoing family lie on the same regular ingoing affine generator, then
	\begin{equation}
		\int_{\lambda_a}^{\lambda_b}r^2\SCross\,d\lambda=0.
		\label{eq:entropy-balance}
	\end{equation}
	If $\SCross\geq0$ throughout a segment issuing from a nondegenerate future-outer entropy-marginal sphere, no later outgoing-family Wald-area-marginal sphere can occur on that segment. A nondegenerate future-inner entropy-marginal sphere necessarily satisfies
	\begin{equation}
		8\pi T_{\ell n}+\frac12(FR-f)
		>\frac{F}{r^2}.
		\label{eq:entropy-inner-threshold}
	\end{equation}
\end{proposition}

\begin{proof}
	Integration of Eq.~\eqref{eq:entropy-cross-compact} gives
	\begin{equation}
		\left[\mathcal J_{\ell|n}\right]_{a}^{b}
		=-\int_{\lambda_a}^{\lambda_b}r^2\SCross\,d\lambda.
	\end{equation}
	The endpoint term vanishes for two entropy-marginal spheres. At a nondegenerate future-outer entropy-marginal sphere, $\mathcal J_{\ell|n}=0$ and its derivative is negative. If $\SCross\geq0$, Eq.~\eqref{eq:entropy-cross-compact} keeps $\mathcal J_{\ell|n}$ nonincreasing, so it cannot return to zero. The local inner inequality follows from $\Lie_n\ThetaW_{(\ell)}>0$ and Eq.~\eqref{eq:entropy-cross}.
\end{proof}

\begin{theorem}[Matter-resolved entropy trapping persistence]
	\label{thm:entropy-persistence}
	Let a regular ingoing affine generator issue from a nondegenerate future-outer entropy-marginal sphere,
	\begin{equation}
		\ThetaW_{(\ell)}=0,
		\qquad
		\ThetaW_{(n)}<0,
		\qquad
		\Lie_n\ThetaW_{(\ell)}<0.
		\label{eq:entropy-outer-data}
	\end{equation}
	Suppose that, on the subsequent regular segment,
	\begin{equation}
		T_{nn}\geq0,
		\qquad
		\SCross\geq0.
		\label{eq:entropy-persistence-condition}
	\end{equation}
	Then
	\begin{equation}
		\ThetaW_{(n)}<0,
		\qquad
		\ThetaW_{(\ell)}<0
	\end{equation}
	throughout the segment, and no later regular entropy-marginal sphere of either radial family can occur. Consequently, a regular exit from an entropy-trapped region along this generator requires either $T_{nn}<0$ or reversal of the algebraic mixed condition,
	\begin{equation}
		8\pi T_{\ell n}+\frac12(FR-f)>\frac{F}{r^2},
	\end{equation}
	somewhere along the relevant cross-transport segment.
\end{theorem}

\begin{proof}
	Proposition~\ref{thm:entropy-focusing} and $T_{nn}\geq0$ make $\ThetaW_{(n)}$ nonincreasing, so its initial negative sign persists. The proof of Proposition~\ref{prop:entropy-balance} shows that $\SCross\geq0$ keeps $\mathcal J_{\ell|n}=Fr^2\ThetaW_{(\ell)}$ negative after it becomes negative immediately beyond the outer entropy-marginal sphere. Since $Fr^2>0$, $\ThetaW_{(\ell)}$ remains negative. The stated alternatives are the contrapositives of these two persistence mechanisms.
\end{proof}

The contrast with the area threshold~\eqref{eq:source-reversals} is important. Scalaron derivatives can support an area-defined inner marginal horizon, but they do not appear explicitly in the entropy-defined threshold. Their effect has been absorbed into the entropy variable itself.

\subsection{Focusing bound and entropy-flux budgets}
\label{sec:entropy-budgets}

With $p=k(\ln F)$, completing the square gives
\begin{equation}
\frac12\theta^2+p^2
=\frac13(\theta+p)^2+\frac16(\theta-2p)^2.
\label{eq:square-bound}
\end{equation}
Proposition~\ref{thm:entropy-focusing} therefore implies, under $T_{kk}\geq0$,
\begin{equation}
\frac{d\ThetaW_{(k)}}{d\lambda}
\leq-\frac13(\ThetaW_{(k)})^2.
\label{eq:entropy-bound}
\end{equation}
For $\ThetaW_{(k)}(\lambda_0)<0$, integration yields the following comparison on $0\leq\lambda-\lambda_0<3/|\ThetaW_{(k)}(\lambda_0)|$:
\begin{equation}
\ThetaW_{(k)}(\lambda)
\leq\frac{\ThetaW_{(k)}(\lambda_0)}
{1+\ThetaW_{(k)}(\lambda_0)(\lambda-\lambda_0)/3}.
\label{eq:entropy-bound-integrated}
\end{equation}
Thus a continuing segment cannot retain finite entropy expansion beyond $3/|\ThetaW_{(k)}(\lambda_0)|$. It must leave the regular domain or develop an expansion divergence no later than that value. This does not by itself identify a curvature singularity. The coefficient $1/3$ is optimal for the algebraic inequality in Eq.~\eqref{eq:square-bound}; attainability by a specified matter model is a separate question.

For the independent cross channel, define
\begin{equation}
B_{{\rm W},\times}^{\pm}
=\int_a^b r^2\max(\pm\SCross,0)\,d\lambda.
\end{equation}
Then
\begin{equation}
\mathcal J(b)=\mathcal J(a)-B_{{\rm W},\times}^+
+B_{{\rm W},\times}^-.
\label{eq:entropy-budget}
\end{equation}
For negative initial entropy flux, marginal recovery requires $B_{{\rm W},\times}^-=B_{{\rm W},\times}^++|\mathcal J(a)|$. The threshold reversal must therefore supply a finite compensation budget; its occurrence alone does not ensure recovery.

Without the affine gauge, the same argument gives
\begin{align}
(\Lie_k-\kappa_k)\ThetaW_{(k)}
&=-\tfrac12\theta_{(k)}^2-[k(\ln F)]^2-\tfrac{8\pi}{F}T_{kk},
\label{eq:entropy-nonaffine-long}\\
(\Lie_n+\kappa_n)\mathcal J_{\ell|n}
&=-r^2\SCross.
\label{eq:entropy-nonaffine-cross}
\end{align}
The second equation is boost invariant, and its positive integrating factor is the same $\mu$ as in Eq.~\eqref{eq:mu}. Hence $[\mu\mathcal J]_a^b=-\int_a^b\mu r^2\SCross\,ds$.

\subsubsection{Conditional obstruction on the regular continuation}
\begin{theorem}[Insufficient compensation before focusing]
\label{thm:competition}
Let $[\lambda_a,\lambda_a+L_{\rm reg})$ be the connected future regular continuation of an ingoing affine generator on which the stated frame and Wald-area variables are defined. Assume
\begin{equation}
\ThetaW_{(n)}(a)<0,\qquad \mathcal J(a)=-d<0,
\qquad d>0.
\label{eq:competition-data}
\end{equation}
Throughout this continuation suppose $F>0$, $T_{nn}\geq0$, and
\begin{equation}
r^2\max(-\SCross,0)\leq K,
\qquad K\geq0,
\label{eq:cross-amplitude-bound}
\end{equation}
for a constant $K$ in the fixed affine normalization. Put $L_F=3/|\ThetaW_{(n)}(a)|$. If
\begin{equation}
K L_F\leq d,
\label{eq:competition-bound}
\end{equation}
neither Wald-area expansion reaches zero anywhere on that regular continuation. In particular, recovery cannot occur before focusing or earlier loss of the stated regularity.
\end{theorem}
\begin{proof}
The longitudinal comparison~\eqref{eq:entropy-bound-integrated} keeps $\ThetaW_{(n)}$ negative and implies $L_{\rm reg}\leq L_F$: a regular continuation through $L_F$ would contradict its divergent negative upper bound. For every point of the open continuation, $0\leq\Delta\lambda<L_{\rm reg}\leq L_F$. Integrating the cross equation gives
\begin{align}
\mathcal J(\lambda)
&=-d-B^+_{{\rm W},\times}+B^-_{{\rm W},\times}\notag\\
&\leq-d+K\Delta\lambda<0.
\label{eq:competition-proof}
\end{align}
The strict inequality follows from $\Delta\lambda<L_F$ and $K L_F\leq d$ when $K>0$; for $K=0$, it follows directly from $d>0$. Since $Fr^2>0$, the outgoing Wald-area expansion is negative as well. No extension beyond $L_{\rm reg}$ is assumed.
\end{proof}
The theorem is a sufficient exclusion criterion. Failure of Eq.~\eqref{eq:competition-bound} does not predict recovery. If the negative source bound is known only up to affine distance $L<L_F$, the same argument gives exclusion on that shorter regular interval whenever $K L<d$. More generally, an established cumulative upper bound $B^-_{{\rm W},\times}(a,\lambda)\leq b(\Delta\lambda)<d$ suffices point by point; retaining $B^+$ strengthens this test. Source estimates must come from a solution, consistent evolution equations, or controlled initial-data bounds, rather than from a freely prescribed scalar profile.

Under $n\mapsto cn$, $\ell\mapsto c^{-1}\ell$ with constant $c>0$, $d$ and $L_F$ scale by $c^{-1}$, while $K$ is unchanged. Thus $K L_F/d$ is invariant. The affine lifetime of this regular spherical description is distinct from geodesic completeness: a central caustic may end the description even when the spacetime and the geodesic continue smoothly. These statements concern the specified generator, without a claim about global event horizons.

\subsection{Area marginality and conformal normalization}
\label{sec:frame-comparison}

Area and Wald-area marginality coincide in direction $k$ precisely when $k(F)=0$ at an area-marginal sphere. In general,
\begin{equation}
\theta_{(k)}=0\quad\Longrightarrow\quad
\ThetaW_{(k)}=k(\ln F),
\end{equation}
so the two sets of marginal spheres can differ. An area minimum can be supported by a scalaron Hessian without a Wald-area minimum; this is a distinction between local geometric variables, not a violation of the entropy-focusing equation.

For the Einstein metric $\widetilde g=Fg$, the rescaled pair
$F^{-1}\ell,F^{-1}n$ has mutual product $-F^{-1}$.
Each rescaled vector is affine when its corresponding
Jordan-frame vector is affine. A jointly normalized pair
is instead
\begin{equation}
\widehat\ell=F^{-1/2}\ell,\quad
\widehat n=F^{-1/2}n,\quad
\widetilde g(\widehat\ell,\widehat n)=-1.
\end{equation}
Its area expansions are $\widehat\theta_{(\widehat k)}=F^{-1/2}\ThetaW_{(k)}$, but the vectors are generally non-affine. In particular,
\begin{equation}
\widehat\kappa_n=F^{-1/2}
\left[\kappa_n+\tfrac12 n(\ln F)\right].
\label{eq:einstein-kappa}
\end{equation}
This prevents a direct substitution of an individually affine vector into a unit-normalized mixed projection. The weighted Jordan-frame flux also differs from the normalized Einstein-frame area flux:
\begin{equation}
\widetilde r^2\widehat\theta_{(\widehat\ell)}
=F^{-1/2}\mathcal J_{\ell|n}.
\end{equation}
Indeed, its Einstein-frame cross derivative is
\begin{equation}
(\Lie_{\widehat n}+\widehat\kappa_n)
(F^{-1/2}\mathcal J_{\ell|n})
=F^{-1}(\Lie_n+\kappa_n)\mathcal J_{\ell|n}.
\end{equation}
Thus the spherical Einstein-frame cross channel is $\widehat{\mathfrak C}_\times=\SCross/F^2$. This identity provides a frame check on the derivative cancellation while retaining the Jordan-frame matter decomposition.

\section{Exact applications and dynamical tests}
\label{sec:examples}

\subsection{Static longitudinal and cross reductions}
	\label{sec:static}

Consider
	\begin{equation}
		ds^2=-A(r)dt^2+\frac{dr^2}{B(r)}+r^2d\Omega^2.
		\label{eq:static-metric}
	\end{equation}
Here $A(r)$ and $B(r)$ are metric functions, $d\Omega^2$ is the unit-two-sphere line element, and a prime denotes $d/dr$. The symbol $A(r)$ in this section is a metric function and should not be confused with the sphere area $\mathcal A=4\pi r^2$. On an open static interval with $A>0$ and $B>0$, let {$K^\mu$ be the future-directed outgoing radial null vector}
	\begin{equation}
		K^\mu=\left(\frac1{\sqrt A},\sqrt B,0,0\right),
		\qquad
		\Q\equiv\frac{B}{A}.
		\label{eq:static-K-Q}
	\end{equation}
	The longitudinal curvature is
	\begin{equation}
		\mathfrak C_K
		\equiv R_{\mu\nu}K^\mu K^\nu
		=-\frac{B'}{r}+\frac{BA'}{rA},
		\label{eq:static-C-long}
	\end{equation}
	and therefore
	\begin{equation}
		\mathord{
			\Q'=-\frac{r}{A}\mathfrak C_K.}
		\label{eq:static-Q-law}
	\end{equation}
Thus longitudinal convergence determines radial monotonicity of $B/A$, recovering the static radial monotonicity relation developed in Ref.~\cite{MunozPalmaStatic}. In $f(R)$ gravity, with $T_{KK}\equiv T_{\mu\nu}K^\mu K^\nu$,
	\begin{equation}
		F\mathfrak C_K
		=8\pi T_{KK}+K^\mu K^\nu\nabla_\mu\nabla_\nu F.
		\label{eq:static-fR-long}
	\end{equation}
This is the static projection of the longitudinal hierarchy.

For the transverse projection, introduce {the ingoing Eddington--Finkelstein coordinate $v$, defined locally by $dv=dt+dr/\sqrt{AB}$,} and
	\begin{equation}
		\Xi(r)\equiv\sqrt{\frac{A}{B}},
		\qquad
		ds^2=-A\,dv^2+2\Xi\,dv\,dr+r^2d\Omega^2.
		\label{eq:EF-metric}
	\end{equation}
With
	\begin{equation}
		\ell^\mu=(\partial_v)^\mu+\frac{A}{2\Xi}(\partial_r)^\mu,
		\qquad
		n^\mu=-\frac1\Xi(\partial_r)^\mu,
		\label{eq:EF-pair}
	\end{equation}
one has $\theta_{(\ell)}=\Xi B/r$ and
	\begin{equation}
		\mathord{
			\frac{d}{dr}(r\Xi B)=r^2\Xi\Ccross.}
		\label{eq:static-cross-law}
	\end{equation}
At a {regular common-zero horizon $r=r_h$, with $A(r_h)=B(r_h)=0$ and $\Xi$ extending finitely and positively,}
	\begin{equation}
		\Ccross\big|_{r_h}=\frac{B'(r_h)}{r_h}.
		\label{eq:horizon-Cx}
	\end{equation}
Hence $B'(r_h)>0$, $B'(r_h)<0$, and $B'(r_h)=0$ give respectively the future-outer, future-inner, and degenerate cross-convergence signs in this orientation. This is the horizon-regular static limit of the cross-focusing criterion developed in Ref.~\cite{MunozPalmaCross}.

The entropy cross law has the static reduction
	\begin{equation}
		\frac{d}{dr}\left[
		\frac{\Xi B}{2}\frac{d}{dr}(Fr^2)
		\right]
		=r^2\Xi\SCross.
		\label{eq:static-entropy-cross}
	\end{equation}
It is the radial transport equation for the entropy flux $\mathcal J_{\ell|n}$ and supplies the entropy-marginal analogue of Eq.~\eqref{eq:static-cross-law}.

Equations~\eqref{eq:static-Q-law}, \eqref{eq:static-cross-law}, and~\eqref{eq:static-entropy-cross} are complementary static normal-sector transport laws. The first controls relative redshift/radial normalization inside a static patch; the second controls horizon crossing and marginal-surface type. Treating them as separate projections prevents a longitudinal NEC argument from being misapplied to an intrinsically transverse horizon question.

\subsection{General Relativity and radial Maxwell fields}

For GR with a cosmological constant $\Lambda$ (with $\Lambda=0$ in the asymptotically flat Reissner--Nordstr\"om specialization below),
	\begin{align}
		\CparL&=8\pi T_{\ell\ell}, \qquad
		\CparN =8\pi T_{nn},
		\label{eq:GR-long}\\
		\Ccross&=\frac1{r^2}-8\pi T_{\ell n}-\Lambda.
		\label{eq:GR-cross}
	\end{align}
For a radial Maxwell field {with electric charge $Q$,}
	\begin{equation}
		T_{\ell\ell}=T_{nn}=0,
		\qquad
		8\pi T_{\ell n}=\frac{Q^2}{r^4}.
		\label{eq:Maxwell-proj}
	\end{equation}
Thus both longitudinal channels saturate, while
	\begin{equation}
		\Ccross=\frac1{r^2}-\frac{Q^2}{r^4}-\Lambda
		\label{eq:RN-Cx}
	\end{equation}
can reverse sign.

For asymptotically flat Reissner--Nordstr\"om, {let $r_+$ and $r_-$ denote the outer and inner horizon radii, respectively. Then}
	\begin{equation}
		r_+r_-=Q^2,
		\qquad r_+>r_-,
	\end{equation}
and
	\begin{align}
		\Ccross(r_+)&=\frac{r_+-r_-}{r_+^3}>0,
		\label{eq:RN-Cx-plus}\\
		\Ccross(r_-)&=-\frac{r_+-r_-}{r_-^3}<0.
		\label{eq:RN-Cx-minus}
	\end{align}
The outer--inner pair is therefore a pure transverse channel reversal in a geometry that saturates longitudinal convergence. This is the simplest demonstration that the standard radial NEC does not control inner-horizon multiplicity.

\begin{figure*}[t]
\centering
\includegraphics[width=0.95\textwidth]{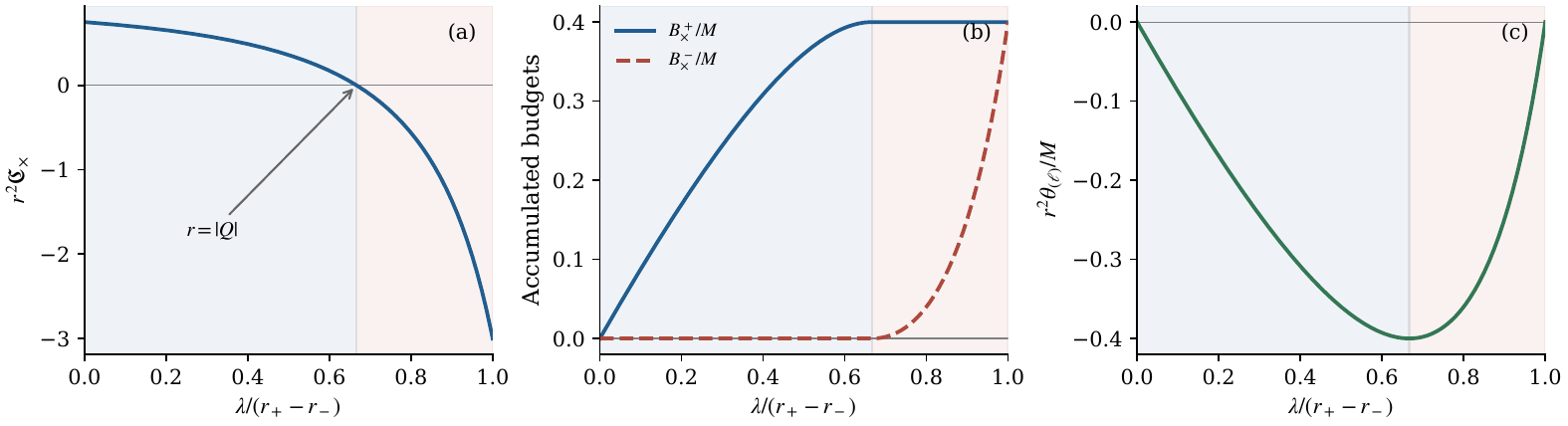}
\caption{Exact compensation along an ingoing RN generator, $M=1$ and $Q/M=0.8$, also representing a fixed-$v$ generator in the charged-Vaidya benchmark with $M(v_0)=1$. The horizontal coordinate is affine distance divided by $r_+-r_-$. Left: the dimensionless weighted source $r^2\Ccross$ reverses at $r=|Q|$. Middle: the accumulated positive and negative budgets, divided by $M$, coincide only at the inner marginal sphere. Right: $r^2\theta_{(\ell)}/M$ remains negative until the cumulative negative budget has compensated the positive contribution. The shaded bands distinguish positive and negative cross sources. These curves are exact solution data, not schematic escape trajectories.}
\label{fig:budget}
\end{figure*}

The stationary example also supplies an explicit compensation budget. In the regular ingoing frame $n=-\partial_r$, take $\lambda=0$ at $r_+$, so $r=r_+-\lambda$. Since $\Y_\times=r-2M+Q^2/r$, where $M$ is the RN mass,
\begin{equation}
\mathcal I_\times(0,\lambda)
=r_+-r-Q^2\left(\frac1r-\frac1{r_+}\right)
=-\Y_\times(r).
\label{eq:RN-budget}
\end{equation}
It is positive strictly between the horizons and returns to zero at $r_-$. The source reverses at $r=|Q|$, where $\Y_\times$ is most negative. The positive and negative budgets between the horizons are equal:
\begin{equation}
B_\times^+=B_\times^-
=r_++r_--2|Q|=2(M-|Q|)>0.
\label{eq:RN-budget-size}
\end{equation}
This explicitly demonstrates that the inner marginal sphere requires compensation of the full outer-to-minimum deficit, not merely a negative local source. Figure~\ref{fig:budget} displays the accumulated balance.

\subsection{A scalaron-active charged $f(R)$ black hole}

Consider the exact four-dimensional Maxwell--$f(R)$ branch of Tang, Wang, and Papantonopoulos~\cite{TangWangPapantonopoulos2021}, written in terms of the total Lagrangian as
	\begin{equation}
		f(R)=R+2c_2\sqrt R,
		\qquad c_2<0.
		\label{eq:Tang-action}
	\end{equation}
Here $c_2$ is a constant parameter of the gravitational Lagrangian. We denote by $q$ the Maxwell charge parameter of this exact solution; it is distinct notation from the Reissner--Nordstr\"om charge $Q$ used above.
The solution has
	\begin{align}
		A(r)=B(r)&=\frac12+\frac{1}{3c_2r}+\frac{q^2}{4r^2},
		\label{eq:Tang-metric}\\
		R(r)&=\frac1{r^2}, \qquad
		F(r)=1+c_2r.
		\label{eq:Tang-F}
	\end{align}
	Let
	\begin{equation}
		m\equiv-\frac{1}{3c_2}>0.
	\end{equation}
	Then
	\begin{equation}
		B(r)=\frac12-\frac mr+\frac{q^2}{4r^2},
		\label{eq:Tang-Bm}
	\end{equation}
	with {two horizon radii} for $0<q^2<2m^2$,
	\begin{equation}
		r_\pm=m\pm\sqrt{m^2-\frac{q^2}{2}},
		\qquad
		r_+r_-=\frac{q^2}{2}.
		\label{eq:Tang-roots}
	\end{equation}
	On the complete inter-horizon interval,
	\begin{equation}
		F(r)=1-\frac{r}{3m}>\frac13,
		\label{eq:Tang-F-positive}
	\end{equation}
so the positive-coupling assumption holds and the scalaron is genuinely nonconstant.

This branch also passes the elementary Dolgov--Kawasaki sign test on the domain considered. Indeed,
	\begin{equation}
		f_{RR}=-\frac{c_2}{2R^{3/2}}
		=\frac{r^3}{6m}>0.
		\label{eq:Tang-fRR}
	\end{equation}
Moreover, a useful pointwise algebraic diagnostic is obtained from the same combination that equals the scalaron mass squared on a constant-curvature background,
	\begin{equation}
		{\mathcal M_{\rm alg}^2(r)}
		\equiv\frac{F-Rf_{RR}}{3f_{RR}}
		=\frac{2m-r}{r^3}>0
		\label{eq:Tang-msq}
	\end{equation}
throughout the inter-horizon interval, since both roots satisfy $r_h<2m$. Because the background curvature is nonconstant, $\mathcal M_{\rm alg}^2(r)$ should not be interpreted by itself as the eigenvalue of a fully decoupled scalaron perturbation operator. This does not constitute a full perturbative-stability proof, because metric, Maxwell, and scalaron perturbations can couple; it shows only that the exact branch used here does not exhibit the elementary local Dolgov--Kawasaki tachyonic sign pathology in the regular $F>0$ domain.

The restriction to this domain is essential for the entropy interpretation. Although $F>0$ throughout the entire inter-horizon region (and up to $r=3m$), the same branch reaches $F=0$ at $r=3m$ and has $F<0$ for larger radii. Accordingly, we use this exact solution as a local inter-horizon diagnostic of the hierarchy, not as a globally viable positive-coupling model.

A direct evaluation of the Ricci tensor in a regular principal radial null frame gives
	\begin{equation}
		{\CparL=\CparN=0}
		\label{eq:Tang-long-saturation}
	\end{equation}
throughout the regular domain. In the static regions where $A>0$ and $B>0$, this result is also recovered from Eq.~\eqref{eq:static-Q-law}; we do not invoke that static-patch identity in the inter-horizon region, where $A=B<0$. The area cross-convergence is
	\begin{equation}
		\Ccross
		=\frac{1}{2r^2}-\frac{q^2}{4r^4},
		\label{eq:Tang-Cx}
	\end{equation}
which is positive at $r_+$ and negative at $r_-$. Thus the exact scalaron-active solution again realizes an outer--inner pair by transverse reversal while longitudinal convergence saturates.

At a static Killing horizon, $\ell(F)=0$ because $F=F(r)$ and the radial component of $\ell^\mu$ vanishes there. The area-marginal and entropy-marginal conditions therefore coincide on these horizons. Moreover, in the regular ingoing Eddington--Finkelstein frame with $\Xi=1$ and $n^\mu=-(\partial_r)^\mu$, one has
	\begin{equation}
		{\ThetaW_{(n)}\big|_{r_h}
			=-\frac{2}{r_h}+\frac{1}{3m-r_h}
			=\frac{3(r_h-2m)}{r_h(3m-r_h)}<0,}
		\label{eq:Tang-Theta-n-horizon}
	\end{equation}
since both roots satisfy $r_h<2m$. Thus the two Killing horizons are future entropy-marginal horizons in the orientation used here. The entropy hierarchy nevertheless gives a different source decomposition. From Theorem~\ref{thm:entropy-cross},
	\begin{equation}
		8\pi T_{\ell n}+\frac12(FR-f)
		=\frac{q^2}{4r^4}+\frac{1}{6mr},
		\label{eq:Tang-entropy-source}
	\end{equation}
	and therefore
	\begin{equation}
		\SCross
		=\frac{F}{r^2}
		-\frac{q^2}{4r^4}-\frac{1}{6mr}.
		\label{eq:Tang-Sx}
	\end{equation}
	Using the horizon equation, one finds
	\begin{equation}
		\SCross(r_h)
		=-\frac{(r_h-m)(r_h-2m)}{2mr_h^3}.
		\label{eq:Tang-Sx-horizon}
	\end{equation}
Since $m<r_+<2m$ and $r_-<m$, the entropy cross-convergence is positive at the outer horizon and negative at the inner horizon. Both the area-defined and entropy-defined horizon pairs therefore require a transverse sign reversal, but the entropy threshold attributes it only to the physical mixed stress and the algebraic $f(R)$ potential.

\subsubsection{Additional Wald-area marginality outside the horizons}

The same solution yields a useful distinction away from the Killing horizons. In the regular frame $\ell=\partial_v+(B/2)\partial_r$, $n=-\partial_r$,
\begin{align}
\theta_{(\ell)}&=B/r,&\theta_{(n)}&=-2/r,\\
\ThetaW_{(\ell)}&=\frac{3B(2m-r)}{2r(3m-r)},&
\ThetaW_{(n)}&=-\frac{3(2m-r)}{r(3m-r)}.
\label{eq:Tang-expansions-all}
\end{align}
Because $r_+<2m<3m$, the sphere $r=2m$ lies in the static positive-coupling domain and has
\begin{equation}
\ThetaW_{(\ell)}=\ThetaW_{(n)}=0,
\qquad B(2m)=\frac{q^2}{16m^2}>0.
\end{equation}
Its area expansions are nonzero. It is a doubly Wald-area-marginal sphere, not a future marginal sphere with strictly negative opposite expansion. Here $Fr^2=r^2-r^3/(3m)$ has a radial maximum, so no forbidden entropy minimum is involved. The signs change from $\ThetaW_{(\ell)}>0$, $\ThetaW_{(n)}<0$ for $r_+<r<2m$ to the opposite signs for $2m<r<3m$. The local conformal-area geometry is therefore different from the Jordan-frame area geometry even within $F>0$.

\begin{figure*}[t]
\centering
\includegraphics[width=0.94\textwidth]{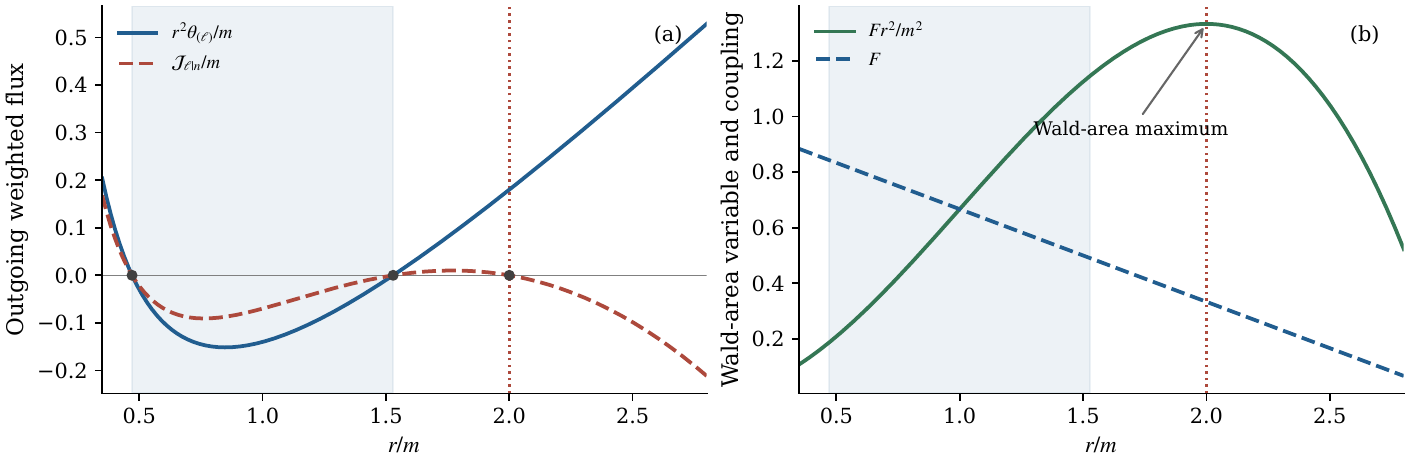}
\caption{Area versus Wald-area data for the exact active-scalaron branch, $q/m=1.2$. Left: outgoing weighted area flux $r^2\theta_{(\ell)}/m$ and Wald-area flux $\mathcal J_{\ell|n}/m$ share the two Killing-horizon zeros, but only the latter also vanishes at $r=2m$. Right: $Fr^2/m^2$ reaches a maximum there, with $F>0$ throughout the displayed interval. The shaded inter-horizon domain is future trapped for both variables. The additional zero at $2m$ is doubly Wald-area marginal and is not an area horizon or an entropy bounce. These off-horizon data distinguish Wald-area marginality from Killing-horizon classification.}
\label{fig:area-wald}
\end{figure*}

\subsection{Regular throats and black-hole-to-white-hole transitions}

At a regular areal-radius turning point along an affine null direction $k^\mu$,
	\begin{equation}
		k(r)=0,
		\qquad
		k[k(r)]>0,
	\end{equation}
Proposition~\ref{prop:transport} gives
	\begin{equation}
		R_{kk}<0.
		\label{eq:throat-NCC}
	\end{equation}
Thus every nondegenerate null minimum of the areal radius---the local null flare-out condition relevant here---violates the longitudinal null convergence condition~\cite{HochbergVisser1998}. In $f(R)$ gravity,
	\begin{equation}
		8\pi T_{kk}+\nabla_k\nabla_kF<0.
		\label{eq:throat-fR}
	\end{equation}
For a throat satisfying this null flare-out condition, physical matter may satisfy $T_{kk}\geq0$ if the scalaron supplies the geometric defocusing; this is the precise local sense in which such modified-gravity throats can avoid exotic \emph{physical matter}, without claiming that all dynamical definitions of a wormhole throat are equivalent.

The entropy statement is sharper. Corollary~\ref{cor:no-entropy-bounce} shows that a minimum of $Fr^2$ is impossible under the physical matter NEC. Hence a geometry may contain an area throat without containing an entropy throat. The distinction follows directly from the different variables and their transport sources.

A trapped-to-antitrapped evolution changes both expansion signs, but the path on which the change is evaluated is essential. Equation~\eqref{eq:general-path} applies to a general evolution path. A nondegenerate zero of $\theta_{(n)}$ along $n$ requires $\CparN<0$; the analogous outgoing transition requires $\CparL<0$. Marginal-pair balances apply when the relevant boundary spheres lie on the same regular cross-transport segment; they do not determine arbitrary marginal-tube evolution. The bi-null hierarchy therefore refines the statement that black-hole-to-white-hole transitions require null convergence violation: it identifies which longitudinal channel creates each areal bounce and which transverse reversal changes the marginal-surface structure. This is consistent with recent kinematical analyses of regular black holes and black-hole-to-white-hole transitions~\cite{BorissovaLiberatiVisser2025,BorissovaLiberatiVisser2026}.

\subsection{A charged-Vaidya dynamical benchmark}
\label{sec:vaidya}

To distinguish propagation on a generator from evolution of a marginal tube, consider the exact Einstein--Maxwell solution with neutral ingoing null dust and constant charge $Q$,
\begin{align}
ds^2&=-H(v,r)dv^2+2dv\,dr+r^2d\Omega^2,\\
H(v,r)&=1-\frac{2M(v)}r+\frac{Q^2}{r^2}.
\label{eq:vaidya-metric}
\end{align}
Charged Vaidya geometries are standard null-fluid solutions~\cite{ChatterjeeGanguliVirmani2016}; fixing $Q$ removes the varying-charge matter complications and leaves a separately conserved source on $r>0$,
\begin{equation}
T_{\mu\nu}=T_{\mu\nu}^{\rm EM}
+\frac{\dot M(v)}{4\pi r^2}(dv)_\mu(dv)_\nu.
\label{eq:vaidya-source}
\end{equation}
A dot means $d/dv$. Positive $\dot M$ describes ingoing positive-energy dust. The normalized frame
\begin{equation}
\ell=\partial_v+\tfrac12H\partial_r,
\qquad n=-\partial_r
\end{equation}
has $\kappa_n=0$, $\nabla_n\ell=0$, and $\kappa_\ell=H_{,r}/2$. Direct evaluation gives
\begin{align}
\theta_{(\ell)}&=H/r,&\theta_{(n)}&=-2/r,\\
\CparL&=2\dot M/r^2,&\CparN&=0,\\
\Ccross&=1/r^2-Q^2/r^4.
\label{eq:vaidya-channels}
\end{align}
Indeed, $(\Lie_\ell-\kappa_\ell)(r\theta_{(\ell)})=H_{,v}=-2\dot M/r$, while
\begin{equation}
\Lie_n(r^2\theta_{(\ell)})
=-\partial_r(rH)=-1+Q^2/r^2.
\end{equation}
The dynamical longitudinal source $\dot M$ therefore coexists with an independent cross source. This example is also an exact solution of $f(R)=R+\alpha R^2$, $\alpha>0$, since $R=T=0$, $F=1$, and all scalaron derivatives vanish. It is a GR/constant-scalaron benchmark, not a dynamical active-scalaron construction.

\begin{figure*}[t]
\centering
\includegraphics[width=0.94\textwidth]{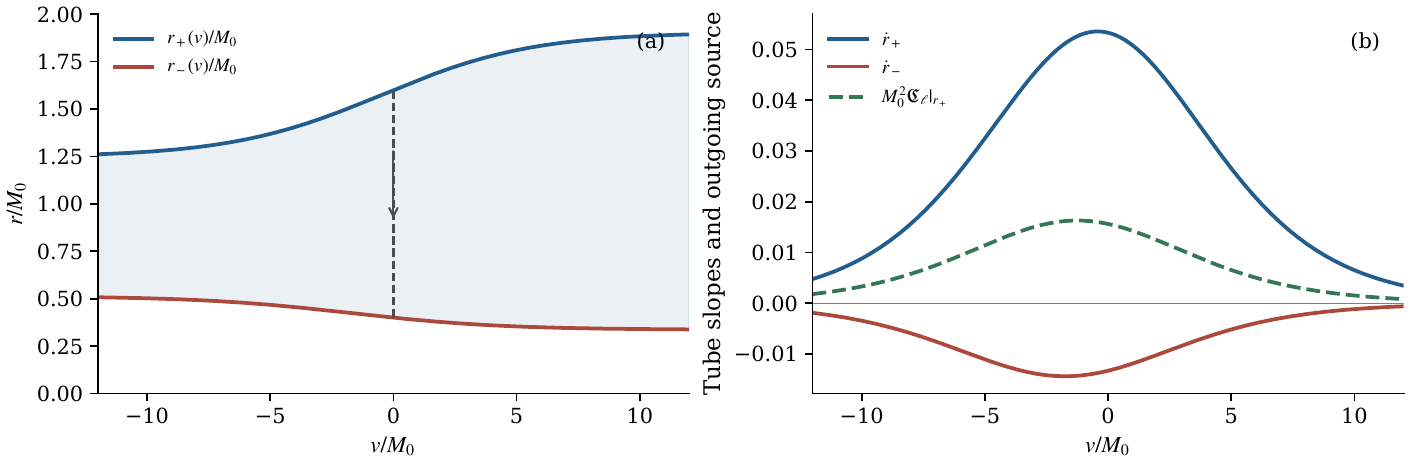}
\caption{Dynamical charged-Vaidya benchmark with the mass profile specified in the text. Left: outer and inner marginal tubes in the $(v,r)$ normal space, with the trapped interval shaded. The dashed vertical segment is one future ingoing null generator at $v=0$, traversed toward decreasing $r$. Right: $\dot r_+$ and $\dot r_-$ have opposite signs under accretion; the positive longitudinal quantity $M_0^2\CparL$ evaluated on the outer tube is shown for comparison. The tube tangent satisfies Eq.~\eqref{eq:vaidya-tube-balance}, whereas the fixed-$v$ generator obeys the cross budget in Fig.~\ref{fig:budget}. Neither panel represents global escape to infinity.}
\label{fig:vaidya}
\end{figure*}

For $M(v)>|Q|$, the marginal tubes have radii
\begin{equation}
r_\pm(v)=M(v)\pm\sqrt{M(v)^2-Q^2}.
\end{equation}
Every ingoing generator has $v=v_0$ and $r=r_+(v_0)-\lambda$. It meets both marginal tubes, and its entire cross budget is Eq.~\eqref{eq:RN-budget} with $M=M(v_0)$. Although the spacetime evolves, $\dot M$ does not enter transport along this fixed-$v$ generator. Both expansions remain negative until the transverse compensation completes at the inner tube; $\theta_{(n)}$ never recovers.

The tube tangent instead follows
\begin{align}
X_h&=\partial_v+\dot r_h\partial_r,
&g(X_h,X_h)&=2\dot r_h,\\
\dot r_h&=\frac{2\dot M}{r_hH_{,r}(r_h)}.
\label{eq:vaidya-tube}
\end{align}
Thus, for accretion, the outer tube is spacelike and the inner tube timelike. At a nondegenerate marginal sphere,
\begin{equation}
X_h(\theta_{(\ell)})
=-\CparL+\dot r_h\Ccross=0,
\label{eq:vaidya-tube-balance}
\end{equation}
which verifies that tube motion balances a longitudinal source against a cross source. It is not the ingoing-generator derivative used in the persistence theorem. For $\dot M<0$, the formal solution violates the outgoing radial matter NEC and reverses the causal signs, without making the saturated ingoing longitudinal channel negative. We do not interpret this classical negative-energy model as a semiclassical evaporation calculation.

Figure~\ref{fig:vaidya} uses the smooth accreting profile $M(v)=M_0[1+0.12\tanh(v/(6M_0))]$, $Q=0.8M_0$. It is a fully specified exact benchmark: the metric, matter, null gauge, marginal trajectories, and recovery integrals are all determined.

\subsection{Exact dynamical recovery with an active scalaron}
\label{sec:active-dynamics}

\subsubsection{A vacuum solution and its regular domain}
To test recovery with evolving curvature and nonconstant $F$, take the total Lagrangian
\begin{equation}
f(R)=\beta R^{3/2},\qquad \beta>0,\qquad R>0,
\label{eq:power-action}
\end{equation}
where $\beta$ has dimensions of length. Power-law $f(R)$ cosmologies are established exact backgrounds~\cite{CliftonBarrow2005}; the contribution here is their explicit null recovery analysis. A spatially flat contracting vacuum solution is
\begin{align}
ds^2&=-dt^2+a(t)^2(d\chi^2+\chi^2d\Omega^2),\\
a(t)&=(\tau/\tau_0)^2,\qquad \tau=t_c-t>0,
\label{eq:power-metric}\\
H&\equiv\dot a/a=-2/\tau,\qquad
R=36/\tau^2,\qquad F=9\beta/\tau.
\label{eq:power-curvature}
\end{align}
Here $t_c$ is a constant, $\tau_0>0$ fixes the scale-factor normalization, $\chi$ is a comoving radial coordinate with dimensions of length, and a dot denotes $d/dt$. Matter is absent: $T_{\mu\nu}=0$. The two independent flat-FLRW field equations reduce to
\begin{align}
3FH^2&=\tfrac12(FR-f)-3H\dot F,\\
-2F\dot H&=\ddot F-H\dot F.
\label{eq:power-field-check}
\end{align}
The respective sides are identically $108\beta/\tau^3$ and $36\beta/\tau^3$ for arbitrary $\beta>0$, $\tau_0>0$, and $\tau>0$. The trace equation also vanishes identically. Appendix~\ref{app:dynamic-check} supplies a direct analytic verification of the curvature, null frame, and transport laws throughout this domain. Moreover $f_{RR}=\beta\tau/8>0$ and $F>0$ for $\tau>0$. We use compact domains with $r=a\chi>0$ and $\tau>0$; no perturbative stability or realistic cosmological viability is inferred from these signs. The singular limit $\tau=0$ is outside the analysis.

\subsubsection{Normalized affine transport and distinct recoveries}
An ingoing affine tangent and its normalized companion are
\begin{equation}
n=a^{-1}(\partial_t-a^{-1}\partial_\chi),\qquad
\ell=\tfrac a2(\partial_t+a^{-1}\partial_\chi).
\label{eq:power-frame}
\end{equation}
They obey $\ell\cdot n=-1$, $\kappa_n=0$, and $\nabla_n\ell=0$, while $\kappa_\ell=aH$. The area and Wald-area expansions are
\begin{align}
\theta_{(\ell)}&=a(1/r-2/\tau),&
\theta_{(n)}&=-\tfrac2a(2/\tau+1/r),\\
\ThetaW_{(\ell)}&=\tfrac a2(2/r-3/\tau),&
\ThetaW_{(n)}&=-\tfrac1a(2/r+3/\tau).
\label{eq:power-expansions}
\end{align}
Direct curvature evaluation yields
\begin{align}
\CparL&=a^2/\tau^2>0,&
\CparN&=4/(a^2\tau^2)>0,\\
\Ccross&=1/r^2-10/\tau^2,&
\SCross&=F(1/r^2-6/\tau^2).
\label{eq:power-channels}
\end{align}
Thus both longitudinal curvature channels are strictly positive, and the physical matter NEC is saturated. The independent cross sources nevertheless permit recovery.

Along $n$, $dr/dt=Hr-1$, so integration gives $r=C\tau^2-\tau$, with $C$ a constant labeling the generator. Choose $C=1/\tau_0$ and put $x=\tau/\tau_0$. Starting at $x=2$, choose $\lambda=0$ there. Then
\begin{equation}
\frac r{\tau_0}=x(x-1),\qquad
\frac\lambda{\tau_0}=\frac{8-x^3}{3},\qquad 1<x\leq2.
\label{eq:power-generator}
\end{equation}
The future direction has decreasing $x$. Both area and Wald-area expansions are initially negative. The outgoing Wald-area expansion first vanishes at $x=5/3$, while the outgoing area expansion first vanishes later, at $x=3/2$:
\begin{align}
(x_{\rm W},\lambda_{\rm W}/\tau_0)&=(5/3,91/81),\\
(x_{\rm A},\lambda_{\rm A}/\tau_0)&=(3/2,37/24).
\label{eq:power-recoveries}
\end{align}
The ingoing expansions stay negative. Both crossings are future inner in their respective classifications, with strictly negative opposite expansion. Their nondegeneracy follows explicitly from
\begin{align}
\left.n(\theta_{(\ell)})\right|_{x=3/2}&=\frac{8}{3\tau_0^2}>0,\\
\left.n(\ThetaW_{(\ell)})\right|_{x=5/3}&=\frac{27}{20\tau_0^2}>0.
\label{eq:power-crossing-slopes}
\end{align} They precede the central caustic at $x=1$, $\lambda/\tau_0=7/3$, where the radial congruence reaches a caustic and the spherical expansions diverge, while the background curvature remains finite: $R=36/\tau_0^2$. This endpoint is distinct from the later cosmological singularity at $\tau=0$. This is a contracting cosmological patch, without an asymptotically flat exterior; neither crossing is a demonstration of black-hole escape.

The two boundary sets can already be read off locally as $r=\tau/2$ and $r=2\tau/3$. Their different intersections with the same affine generator are a fully dynamical distinction between area and Wald-area trapping. Longitudinal NCC violation is unnecessary for these cross recoveries, and no Wald-area minimum along $n$ occurs.

\subsubsection{Closed compensation integrals}
\begin{figure*}[t]
\centering
\includegraphics[width=\textwidth]{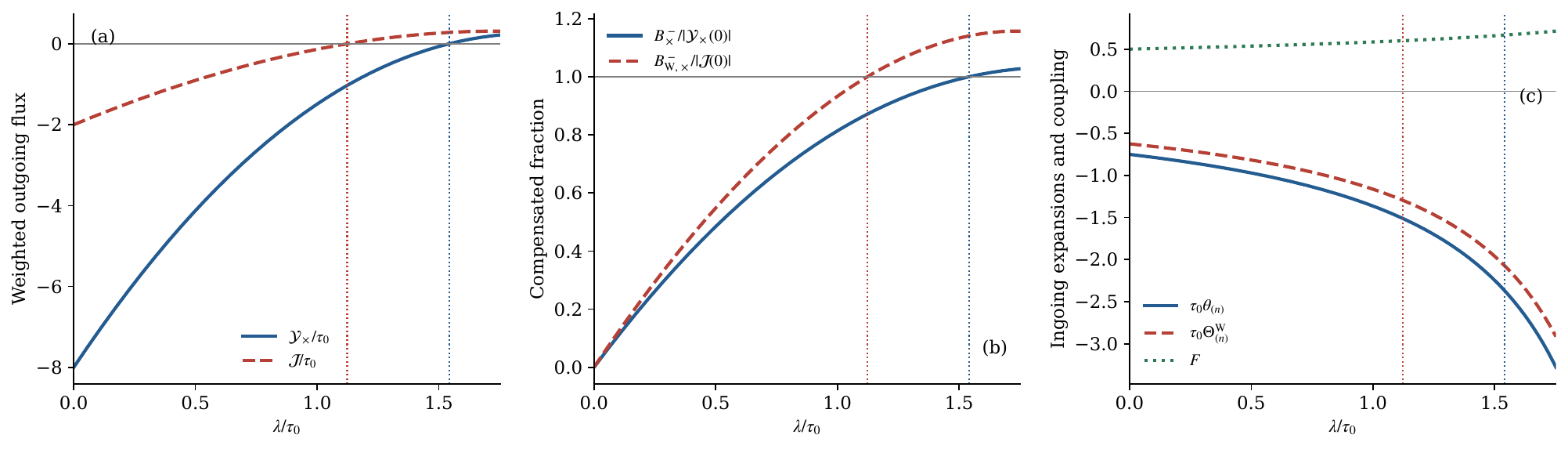}
\caption{Dynamical vacuum recovery in $f(R)=\beta R^{3/2}$, along the affine generator in Eq.~\eqref{eq:power-generator}, with $\beta=\tau_0/9$. Left: weighted area flux $\Y_\times/\tau_0$ and Wald-area flux $\mathcal J/\tau_0$ recover at different affine distances. Middle: the piecewise accumulated negative budgets in Eq.~\eqref{eq:power-piecewise-budgets}, divided by their initial deficits; unity marks completed compensation. The Wald-area negative budget plateaus after its source changes sign near the end of the plotted interval. Right: ingoing area and Wald-area expansions remain negative, while $F$ varies throughout. Vertical lines mark Wald-area recovery at $91/81$ and area recovery at $37/24$ in units of $\tau_0$. The plotted interval ends before the central caustic. Both longitudinal curvature channels are positive, and physical matter is absent.}
\label{fig:active-dynamics}
\end{figure*}

For the normalization in Eq.~\eqref{eq:power-frame}, the transported fluxes on this generator are
\begin{align}
\Y_\times(x)&=\tau_0x^3(x-1)(3-2x),\\
\mathcal J(x)&=\tfrac{9\beta}{2}x^2(x-1)(5-3x).
\label{eq:power-fluxes}
\end{align}
Consequently their exact integrated sources are
\begin{align}
\int_0^{\lambda(x)}r^2\Ccross\,d\lambda'
&=-8\tau_0-\Y_\times(x),\\
\int_0^{\lambda(x)}r^2\SCross\,d\lambda'
&=-18\beta-\mathcal J(x).
\label{eq:power-integrals}
\end{align}
Each source stays negative from the initial point through its first marginal recovery, so the positive budgets vanish there. The negative budgets required for first recovery are exactly
\begin{equation}
B^-_\times(0,\lambda_{\rm A})=8\tau_0,
\qquad
B^-_{{\rm W},\times}(0,\lambda_{\rm W})=18\beta.
\label{eq:power-budget-values}
\end{equation}
Their different magnitudes should not be compared as energies: they compensate different flux variables. At the earlier Wald-area recovery, the area flux is still $-250\tau_0/243<0$; at the area recovery, the Wald-area flux is already $81\beta/32>0$. Figure~\ref{fig:active-dynamics} displays the completed and incomplete compensations. This exact solution therefore tests the time-dependent scalaron sector and shows how a completed budget for one definition of trapping can coexist with an incomplete budget for the other.
For the full interval $1<x\leq2$, the accumulated negative budgets require a piecewise expression after a source changes sign. The area and Wald-area source zeros are
\begin{equation}
x_{s,\rm A}=1+\frac1{\sqrt{10}},\qquad
x_{s,\rm W}=1+\frac1{\sqrt6}.
\label{eq:power-source-zeros}
\end{equation}
Writing $Z_{\rm A}=\Y_\times$ and $Z_{\rm W}=\mathcal J$, one has, for $i={\rm A},{\rm W}$,
\begin{align}
B_i^-(x)&=Z_i\!\left(\max\{x,x_{s,i}\}\right)-Z_i(2),\\
B_i^+(x)&=B_i^-(x)-[Z_i(x)-Z_i(2)].
\label{eq:power-piecewise-budgets}
\end{align}
Here $B_{\rm A}^\pm\equiv B_\times^\pm$ and $B_{\rm W}^\pm\equiv B_{{\rm W},\times}^\pm$. Before the corresponding source zero the positive budget vanishes; afterwards the negative budget is constant and the positive budget grows. This distinction matters for the small post-recovery tail in Fig.~\ref{fig:active-dynamics}.

For $\beta=\tau_0/9$ on $3/2\leq x\leq2$, the negative weighted sources obey $r^2\max(-\Ccross,0)\leq9$ and $r^2\max(-\SCross,0)\leq5/2$. Equation~\eqref{eq:recovery-distance-bound} therefore requires $\lambda_{\rm A}\geq8\tau_0/9$ and $\lambda_{\rm W}\geq4\tau_0/5$, consistent with the exact crossing positions. The combined obstruction of Theorem~\ref{thm:competition} does not exclude this example: $L_F=24\tau_0/5$ initially, so its sufficient small-compensation condition is not satisfied. The example tests completed recovery, while that theorem applies to source estimates for which recovery is too slow.

\section{Discussion and conclusions}
\label{sec:conclusions}

The central question addressed here is how much change is needed for a negative radial null expansion to recover, and whether that change can occur within a regular segment. The companion Letter~\cite{LoboPRLCompanion} supplies the underlying area and Wald-area persistence obstructions. The present paper develops their quantitative continuation through non-affine covariance, exact compensation budgets, a necessary recovery distance, and a conditional obstruction combining cross-source amplitude with the longitudinal focusing bound. The obstruction applies to initially trapped interior data and to the connected regular continuation on which its assumptions hold. Failure of its sufficient inequality does not imply recovery. These statements retain the transport direction, null normalization, and domain assumptions explicitly.

The budgets distinguish a local sign reversal from a completed marginal recovery. Starting with a negative weighted flux, the negative source must compensate both its initial deficit and every accumulated positive contribution. This accounting remains valid when a pointwise persistence hypothesis fails. When an upper bound on the negative weighted Wald-area source is available, comparison with the longitudinal focusing length can exclude recovery altogether on the regular continuation. This combined obstruction gives an application beyond the sign criterion: a negative cross source may exist everywhere and still be too weak to produce a regular exit before focusing or loss of regularity.

In metric $f(R)$ gravity, $Fr^2$ separates the sources especially clearly. The established longitudinal generalized-expansion law retains a nonpositive scalar-gradient square and the physical matter projection. In the weighted spherical cross equation all scalaron derivatives cancel, leaving physical mixed stress, the algebraic potential $FR-f$, and sphere curvature. The conformal calculation verifies this cancellation without confusing individually affine normals with a jointly normalized pair. Matter positivity, ordinary null convergence, and Wald-area trapping are therefore different tests. The cancellation does not make scalaron dynamics irrelevant: those dynamics determine the solution and the transported variable, even though derivatives no longer appear explicitly in the cross source.

The exact applications establish what the additional analysis contributes. RN gives a closed outer-to-inner compensation budget. The charged nonconstant-curvature solution gives an off-horizon doubly Wald-area-marginal sphere at a maximum of the conformal area, within a local positive-coupling domain. Charged Vaidya separates evolution of marginal tubes from fixed-generator propagation. The active-scalaron vacuum example then goes further: area and Wald-area expansions recover at different, analytically determined affine positions while both longitudinal curvature channels remain strictly positive. Its closed budgets and nondegenerate crossing slopes show that one definition of trapping can have recovered while the other has not. The piecewise budgets also distinguish negative-source accumulation from the later positive-source contribution. The background is an established power-law solution; the explicit recovery comparison, evaluated with general analytic identities, is the application developed here.

These examples are benchmarks rather than claims of global black-hole escape. The power-law solution is a contracting cosmological patch, and the charged static branch loses positive coupling outside the stated domain. In all cases, a marginal crossing concerns the chosen generator. A central caustic need not be a curvature singularity, and a future inner marginal sphere need not be a stable Cauchy horizon. Mass inflation and strong cosmic censorship require their own dynamical and regularity analysis~\cite{PoissonIsrael1990,Dafermos2003,LukOh2019}; global traversability and topological censorship require additional causal hypotheses~\cite{FriedmanSchleichWitt1993}. The finite-segment budgets are not complete-geodesic ANEC bounds or normalization-independent energies.

The natural next application is to measure the cumulative budgets in double-null evolutions with a genuinely dynamical scalaron and physically specified matter. The vacuum example provides exact code checks for this task, while the combined obstruction suggests quantities to bound from initial data. Such calculations could test whether a negative source merely slows trapping or actually completes a marginal recovery before a caustic or a singular regime. A second direction is to determine the stability and persistence of these recovery patterns under perturbations of the backgrounds, keeping that question separate from elementary signs such as $F>0$ and $f_{RR}>0$.

Beyond metric $f(R)$ gravity, the relevant entropy variable and mixed transport equation must be derived from the new field equations rather than assumed. Beyond spherical symmetry, shear, angular dependence, and normal-bundle terms alter the cross equation and its natural weights. The present framework identifies the ingredients that such extensions must control: a well-defined flux variable, its covariant transport law, a source estimate, and the regular domain in which longitudinal focusing and transverse compensation can be compared. These ingredients connect local trapping criteria to quantitative questions that exact solutions and numerical evolution can answer.

\begin{acknowledgments}
FSNL acknowledges funding from the Funda\c{c}\~ao para a Ci\^encia e a Tecnologia (FCT) through national funds under the research grant UID/04434/2025 (DOI 10.54499/UID/04434/2025), and support from the FCT Scientific Employment Stimulus contract with reference CEECINST/00032/2018.
\end{acknowledgments}

\appendix

\section{Coordinate derivation of the spherical cross identity}
\label{app:cross}

Use double-null coordinates {$(u,v)$, with $\sigma(u,v)$ the normal-space conformal factor; commas on $r$ or $F$ below denote partial differentiation, e.g. $r_{,u}\equiv\partial r/\partial u$ and $F_{,uv}\equiv\partial^2F/(\partial u\partial v)$,}
	\begin{equation}
		ds^2=-2e^{-2\sigma(u,v)}du\,dv+r^2(u,v)d\Omega^2,
		\label{eq:double-null-app}
	\end{equation}
	with
	\begin{equation}
		n^\mu=e^{2\sigma}(\partial_u)^\mu,
		\qquad
		\ell^\mu=(\partial_v)^\mu.
	\end{equation}
	Then $n^\mu$ is affine, $\nabla_n\ell^\mu=0$, and
	\begin{equation}
		\theta_{(n)}=\frac{2e^{2\sigma}r_{,u}}{r},
		\qquad
		\theta_{(\ell)}=\frac{2r_{,v}}{r}.
	\end{equation}
	A direct calculation gives
	\begin{equation}
		G_{\ell n}
		=\frac{1}{r^2}
		+\frac{2e^{2\sigma}r_{,u}r_{,v}}{r^2}
		+\frac{2e^{2\sigma}r_{,uv}}{r}.
	\end{equation}
	On the other hand,
	\begin{equation}
		\Lie_n\theta_{(\ell)}
		+\theta_{(\ell)}\theta_{(n)}
		=\frac{2e^{2\sigma}r_{,uv}}{r}
		+\frac{2e^{2\sigma}r_{,u}r_{,v}}{r^2},
	\end{equation}
	which proves Eq.~\eqref{eq:cross-focusing}.

	\section{Derivation of the entropy cross identity}
	\label{app:entropy-cross}

	For a spherically symmetric scalar $F(u,v)$ in the gauge of Appendix~\ref{app:cross},
	\begin{align}
		\nabla_\ell\nabla_nF
		&=e^{2\sigma}F_{,uv},
		\label{eq:app-hess}\\
		\Box F
		&=-2e^{2\sigma}\left[
		F_{,uv}+\frac{r_{,u}F_{,v}+r_{,v}F_{,u}}{r}
		\right].
		\label{eq:app-box}
	\end{align}
	Equivalently,
	\begin{equation}
		\Box F
		=-2\nabla_\ell\nabla_nF
		-\theta_{(\ell)}n(F)
		-\theta_{(n)}\ell(F).
		\label{eq:app-null-box}
	\end{equation}
	Since
	\begin{equation}
		\mathcal J_{\ell|n}=\Lie_\ell(Fr^2),
	\end{equation}
	one finds
	\begin{align}
		\Lie_n\mathcal J_{\ell|n}
		={}&-F+r^2FG_{\ell n}
		+r^2\nabla_\ell\nabla_nF
		\notag\\
		&+r^2\theta_{(\ell)}n(F)
		+r^2\theta_{(n)}\ell(F).
	\end{align}
	Using Eq.~\eqref{eq:Pmix-eq}, followed by Eq.~\eqref{eq:app-null-box}, gives Eq.~\eqref{eq:entropy-cross}.

\section{Cross covariance and conformal check}
\label{app:boost}

For a general normalized radial frame, $\nabla_n\ell=-\kappa_n\ell$ implies
\begin{equation}
\Lie_n\theta_{(\ell)}
=-\kappa_n\theta_{(\ell)}-\theta_{(n)}\theta_{(\ell)}-\Ccross.
\end{equation}
Multiplication by $r^2$ proves Eq.~\eqref{eq:nonaffine-cross}. Differentiating $\mathcal J=\ell(Fr^2)$ adds the same $-\kappa_n\mathcal J$ to the affine calculation in Appendix~\ref{app:entropy-cross}. The remaining Hessian and gradient terms cancel exactly as before, proving Eq.~\eqref{eq:entropy-nonaffine-cross}.

For the conformal metric $\widetilde g=Fg$,
\begin{equation}
\widetilde\nabla_X X
=\nabla_X X+X(\ln F)X
\end{equation}
when $X$ is null. Rescaling by $F^{-1/2}$ therefore yields Eq.~\eqref{eq:einstein-kappa}. Differentiating $F^{-1/2}\mathcal J$ along $F^{-1/2}n$ and adding $\widehat\kappa_nF^{-1/2}\mathcal J$ cancels the remaining normalization derivative. The result is $F^{-1}(\Lie_n+\kappa_n)\mathcal J$, as used in Sec.~\ref{sec:frame-comparison}. This calculation uses a jointly normalized pair; the individually affine rescaling would not preserve that normalization.

\section{Analytic verification of the dynamical benchmark}
\label{app:dynamic-check}
For Eq.~\eqref{eq:power-metric}, $\dot H=-2/\tau^2$ and the nonzero independent Ricci components in comoving coordinates are
\begin{align}
R_{tt}&=-6/\tau^2,\qquad R_{\chi\chi}=10a^2/\tau^2,\\
R_{\theta\theta}&=10r^2/\tau^2,\qquad
R_{\phi\phi}=\sin^2\theta\,R_{\theta\theta}.
\label{eq:app-power-ricci}
\end{align}
They give $R=36/\tau^2$. Moreover,
\begin{align}
f&=216\beta/\tau^3,\qquad FR-f=108\beta/\tau^3,\\
\dot F&=9\beta/\tau^2,\qquad  \ddot F=18\beta/\tau^3,\\
\Box F&=-\ddot F-3H\dot F=36\beta/\tau^3.
\label{eq:app-power-scalar}
\end{align}
These expressions prove both components of Eq.~\eqref{eq:power-field-check} and $3\Box F+FR-2f=0$ for all $\tau>0$. Homogeneity and isotropy leave no additional independent metric equation.

The normal-space connection has $\Gamma^t_{\chi\chi}=a^2H$ and $\Gamma^\chi_{t\chi}=H$. Substitution of Eq.~\eqref{eq:power-frame} gives $\nabla_n n=\nabla_n\ell=0$ directly. Contracting Eq.~\eqref{eq:app-power-ricci} yields the two positive longitudinal channels in Eq.~\eqref{eq:power-channels}; the mixed Einstein contraction is $G_{\ell n}=10/\tau^2$. With $T_{\ell n}=0$, Eq.~\eqref{eq:app-power-scalar} then gives the stated $\SCross$. This independently checks the geometric and field-equation source calculations.

On the selected generator, $n=-1/(\tau_0x^2)\,d/dx$ when acting on restricted scalars. Differentiating the exact flux polynomials gives
\begin{align}
\frac{d\Y_\times}{dx}
&=\tau_0(-10x^4+20x^3-9x^2),\\
\frac{d\mathcal J}{dx}
&=\frac{9\beta}{2}(-12x^3+24x^2-10x).
\label{eq:app-power-polynomials}
\end{align}
Consequently,
\begin{align}
n(\Y_\times)&=10(x-1)^2-1=-r^2\Ccross,\\
n(\mathcal J)&=\frac{9\beta}{\tau_0x}
\left[6(x-1)^2-1\right]=-r^2\SCross.
\label{eq:app-power-transport}
\end{align}
The initial values at $x=2$ therefore prove Eq.~\eqref{eq:power-integrals} by the fundamental theorem of calculus. The source signs change only at Eq.~\eqref{eq:power-source-zeros} on $x>1$, proving the piecewise positive/negative budgets. Direct differentiation also gives
\begin{equation}
n(\ThetaW_{(n)})
=-\frac12\theta_{(n)}^2-\frac{1}{\tau_0^2x^6},
\label{eq:app-power-longitudinal}
\end{equation}
since $n(\ln F)=1/(\tau_0x^3)$. The ingoing Wald-area expansion is strictly negative for $x>1$. The only outgoing marginal roots in the open interval $1<x<2$ are $5/3$ and $3/2$ for the respective fluxes; $x=1$ is the caustic endpoint. At each root the cross identity gives the positive slopes in Eq.~\eqref{eq:power-crossing-slopes}, establishing the first, nondegenerate recovery classifications without extrapolation through a caustic.

\end{document}